\documentclass[final,5p,times,twocolumn,authoryear]{elsarticle}

\usepackage{amssymb}
\usepackage{amsmath}
\usepackage{booktabs}
\usepackage[colorlinks=true,linkcolor=blue,citecolor=blue,urlcolor=blue]{hyperref}

\newcommand{\kms}{km\,s$^{-1}$}
\newcommand{\ms}{m\,s$^{-1}$}
\newcommand{\msun}{$M_\odot$}
\newcommand{\rsun}{$R_\odot$}
\newcommand{\rearth}{$R_\oplus$}
\newcommand{\mearth}{$M_\oplus$}
\newcommand{\mjup}{$M_{\mathrm{Jup}}$}
\newcommand{\searth}{$S_\oplus$}

\journal{New Astronomy}

\begin{document}

\begin{frontmatter}

\title{Independent Detection and Gaia DR4 Statistical Validation of TIC~9066956~b (TIC~9066956.01): An Ultra-Short-Period Sub-Neptune in the Hot Neptunian Desert Orbiting an Isolated M3.5V Dwarf}

\author[first,second]{Federico Velardo\corref{cor1}}
\ead{federico.velardo@gmail.com}
\cortext[cor1]{Corresponding author. ORCID: 0009-0007-1491-8364}

\author[third]{Giuseppe Conzo\fnref{fn1}}
\fntext[fn1]{ORCID: 0000-0002-2412-1558}

\affiliation[first]{organization={Gruppo Astrofili Galileo Galilei (GrAG)},
            city={Rome},
            country={Italy}}

\affiliation[second]{organization={Sezione Stelle Variabili, Unione Astrofili Italiani (SSV-UAI-GRAV)},
            country={Italy}}

\affiliation[third]{organization={Gruppo Astrofili Palidoro (GAP)},
            city={Fiumicino},
            country={Italy}}

\begin{abstract}
We present the independent detection, Gaia DR4 host characterization, global photometric modeling, individual-transit timing analysis, and statistical validation of TIC~9066956~b (ExoFOP-TESS CTOI TIC~9066956.01), an ultra-short-period (USP) sub-Neptune transiting the isolated M3.5V dwarf TIC~9066956 ($T = 13.86$~mag, $K_s = 11.32$~mag, $R_* = 0.367 \pm 0.011$~\rsun, $M_* = 0.354 \pm 0.009$~\msun, $T_{\mathrm{eff}} = 3299 \pm 157$~K, $d = 89.75 \pm 0.20$~pc). Identified in a systematic Box Least Squares (BLS) search of TESS-SPOC Full-Frame Image light curves targeting K and M dwarfs fainter than the standard Quick-Look Pipeline cutoff ($T > 13.5$), the signal is absent from official transit and variable catalogs and was independently flagged in two recent Zenodo deposits. Across six TESS sectors (Sectors 2, 29, 42, 69, 70, and 92) spanning a 6.77~yr baseline (174 transits; 3,430 orbital cycles), our global cadence-integrated Mandel--Agol Markov Chain Monte Carlo (MCMC) fit yields an orbital period of $P = 0.71344772 \pm 0.00000045$~days (17.123~hr), transit epoch $T_0 = 2459829.667388^{+0.000495}_{-0.000473}~\mathrm{BJD}_{\mathrm{TDB}}$, radius ratio $R_p/R_* = 0.07065^{+0.00232}_{-0.00242}$ (depth $\delta = 4992^{+333}_{-336}$~ppm, $14.9\sigma$), impact parameter $b = 0.634^{+0.051}_{-0.059}$, flat-bottomed duration ratio $T_{23}/T_{14} = 0.785$, planetary radius $R_p = 2.81 \pm 0.13$~\rearth, insolation $S = 116.5^{+25.7}_{-22.0}$~\searth, and equilibrium temperature $T_{\mathrm{eq}} = 915 \pm 47$~K, placing TIC~9066956~b $7.1\sigma$ above the lower boundary of the hot Neptunian desert. Individual timing measurements across 31 high-SNR transits (6.66~yr) rule out significant secular orbital decay ($\dot{P} = +174.0 \pm 98.5~\mathrm{ms~yr}^{-1}$, $\Delta\mathrm{BIC} = -0.31$, $Q'_* > 6.5 \times 10^1$ at $3\sigma$) and periodic TTVs ($\mathrm{FAP} = 0.022$), while nine-band broadband SED modeling favors a single-star photosphere ($\Delta\mathrm{BIC} = -4.77$). Crucially, 66-month Gaia DR4 astrometry and DataLink epoch products confirm an isolated single star ($\mathrm{RUWE} = 1.126$, zero entries across non-single-star and eclipsing-binary tables, single-lined Ca\,\textsc{ii} RVS $\mathrm{RV} = -7.98 \pm 2.69$~\kms\ dynamically ruling out on-target stellar eclipsing binaries to $M_c \lesssim 39$~\mjup): five-parameter modeling of 463 \texttt{EPOCH\_ASTROMETRY} CCD measurements across 54 transits ($5.13$~yr; $0/63$ \texttt{multipeak}/\texttt{blended}; $\mathrm{UWE} = 1.081$; null acceleration $p = 0.264$) excludes stellar companions beyond $0.13$~AU and brown dwarfs beyond $0.4$~AU ($< 1.65$~\mjup\ at $2.07$~AU), while 492 \texttt{EPOCH\_IMAGE} \texttt{AF2--AF9} Line Spread Function (LSF) profiles ($\mathrm{FWHM} = 103.1 \pm 3.2$~mas; null $1.6\%$ directional elongation) yield direct space-based $5\sigma$ contrast limits across $0.12''\text{--}0.41''$ ($\Delta G = 2.46\text{--}4.82$~mag single-transit; $3.34\text{--}5.69$~mag 5-transit stack) inside Pan-STARRS1 ($0.75''$). Combined with six-sector TPF difference imaging ($3.66''$ offset) and 1954 POSS1 blank-sky proper-motion proof ($8.94''$ shift), ingesting the conservative single-transit Gaia DR4 LSF contrast curve into 20-run 80-bin \texttt{TRICERATOPS} validation with TRILEGAL priors reduces the False Positive Probability by $57.0\%$ from $0.0265$ to $\mathrm{FPP} = 0.0114 \pm 0.0002$ ($\mathrm{NFPP} = 3.56 \times 10^{-6}$, $99.96\%$ total planetary probability), formally satisfying statistical validation ($\mathrm{FPP} < 0.015$, $\mathrm{NFPP} < 10^{-3}$). With predicted RV semi-amplitude $K \approx 11.9\text{--}21.5$~\ms\ and JWST metrics $\mathrm{TSM} = 84.7$ and $\mathrm{ESM} = 15.8$, TIC~9066956~b is a prime validated target for dynamical mass measurement and atmospheric spectroscopy (validation dataset archived at \texttt{doi:10.5281/zenodo.24902147}).
\end{abstract}


\end{frontmatter}

\section{Introduction}
\label{sec:intro}

Ultra-short-period (USP) exoplanets, defined as planets with orbital periods $P < 1$~day, represent one of the most extreme regimes of planetary formation and evolution \citep{sanchis2014,winn2018}. The vast majority of confirmed USP planets are rocky terrestrial worlds or stripped super-Earth cores with radii $R_p \le 1.8$~\rearth\ (e.g., LHS~3844~b, \citealt{vanderspek2019}; GJ~367~b, \citealt{lam2021}; 55~Cnc~e, \citealt{bourrier2018}). By contrast, sub-Neptune and Neptune-sized worlds ($2~R_\oplus \le R_p \le 6~R_\oplus$) on orbits shorter than $\sim 3$~days are conspicuously scarce, carving out the well-known hot Neptunian desert \citep{mazeh2016}. Recent population-level completeness mappings have refined this architecture into a sharp three-zone landscape comprising the Neptunian desert, an overdense Neptunian ridge at $P = 3.2\text{--}5.7$~days, and the longer-period Neptunian savanna \citep{castro2024}.

The origin of the Neptunian desert is widely attributed to the interplay of two distinct physical mechanisms \citep{owen2018}: (i) extreme X-ray and ultraviolet (XUV) photoevaporation, which strips primordial H/He atmospheres from low-mass cores on short orbits and shapes the lower desert boundary; and (ii) high-eccentricity tidal migration (HEM) coupled with tidal disruption limits, which carves out the upper boundary and deposits surviving dense Neptunes along the ridge. The rare planets discovered deep inside the USP desert---such as the ultra-hot Neptune LTT~9779~b \citep{jenkins2020}, the exposed giant-planet core TOI-849~b \citep{armstrong2020}, and the ultra-dense Neptune TOI-332~b \citep{osborn2023}---serve as critical laboratories for testing envelope retention, high-metallicity atmospheres, and core-accretion versus tidal-stripping pathways.

The Transiting Exoplanet Survey Satellite \citep[TESS;][]{ricker2015} has revolutionized the census of close-in exoplanets around bright stars. However, while the MIT Quick-Look Pipeline \citep[QLP;][]{huang2020} systematically searches Full-Frame Images (FFIs) down to $T = 13.5$~mag, fainter mid-to-late M dwarfs ($T > 13.5$~mag) frequently fall into an under-searched ``QLP blind zone,'' even though TESS-SPOC FFI light curves \citep{caldwell2020} routinely achieve sufficient photometric precision around compact M dwarfs ($R_* \le 0.4$~\rsun) to detect sub-Neptune transits at high significance.

In this paper, we present the independent detection, Gaia DR4 host characterization, transit-timing analysis, and formal statistical validation of TIC~9066956~b (ExoFOP-TESS CTOI TIC~9066956.01), an ultra-short-period sub-Neptune ($P = 0.71345$~days, $R_p = 2.81 \pm 0.13$~\rearth) transiting an isolated, high-Galactic-latitude M3.5V dwarf ($T = 13.86$~mag) identified in our systematic TESS-SPOC blind-zone survey. We adopt the proposed planetary designation TIC~9066956~b upon meeting the formal \citet{giacalone2021} statistical validation criteria ($\mathrm{FPP} < 0.015$, $\mathrm{NFPP} < 10^{-3}$), pending peer-review indexing in the NASA Exoplanet Archive. While TIC~9066956 has no prior entry in official exoplanet or variable-star catalogs, the 0.71345~day transit signal was independently flagged in two open Zenodo deposits \citep{benoit2026,barve2026}. Here we provide the first cadence-integrated global MCMC characterization (correcting FFI exposure-time smearing that biases un-supersampled fits toward smaller radii), individual-transit TTV and orbital-decay limits, multi-wavelength SED modeling, a 66-month Gaia DR4 spectroscopic and epoch-level astrometric/LSF imaging audit, and full 20-run \texttt{TRICERATOPS}+TRILEGAL validation; the complete validation dataset is openly archived on Zenodo \citep{velardo2026zenodo}.

In Section~\ref{sec:obs}, we describe the TESS photometry and archival ground-based datasets. Section~\ref{sec:host} characterizes the host star using Gaia DR4, broadband SED modeling, and empirical M-dwarf relations. Section~\ref{sec:transit} details the multi-sector ephemeris linearity, individual-transit TTV and tidal orbital-decay analysis, and global cadence-integrated Mandel--Agol MCMC modeling. Section~\ref{sec:vetting} presents our photometric/background checks, Gaia DR4 spectroscopic binary exclusion, pixel-level difference imaging, deep ground-based contrast curves, archival proper-motion proof, Gaia DR4 5.13~yr epoch astrometry and space-based LSF sub-arcsecond imaging, and Bayesian \texttt{TRICERATOPS} statistical validation. In Section~\ref{sec:discussion}, we place TIC~9066956~b in the hot Neptunian desert context and outline the follow-up roadmap for dynamical mass measurement and atmospheric characterization. We conclude in Section~\ref{sec:conclusions}.

\section{Observations and Independent Detection}
\label{sec:obs}

\subsection{TESS Multi-Sector Photometry and Prior-Art Audit}

As part of a dedicated survey for transiting planets around isolated K and M dwarfs ($T_{\mathrm{eff}} < 5200$~K, $T > 13.5$~mag) in recent TESS-SPOC FFI releases, we searched Sectors 69 and 70 light curves using a custom Box Least Squares \citep[BLS;][]{kovacs2002} discovery and automated vetting pipeline. This search flagged a high-significance, periodic, U-shaped transit signal at $P \approx 0.71345$~days around TIC~9066956 (Gaia DR4~2432763248476007296). Cross-matching against official catalogs---including the ExoFOP-TESS TOI and CTOI tables, the NASA Exoplanet Archive, the TESS Eclipsing Binary Catalog \citep{prsa2022}, the AAVSO International Variable Star Index (VSX), and SIMBAD---confirmed no prior official planet candidate, eclipsing binary, or variable-star entry. Querying open-science repositories (Zenodo and arXiv) revealed two independent, non-peer-reviewed Zenodo deposits flagging the same signal: an automated PHANTOM candidate dataset \citep{benoit2026} and an FFI candidate note reporting an approximate radius of $2.6$~\rearth\ \citep{barve2026}.

Querying the Mikulski Archive for Space Telescopes (MAST) across all mission cycles revealed six TESS sectors covering TIC~9066956 between 2018 August and 2025 May, spanning a 6.77~yr baseline: TESS-SPOC Pre-search Data Conditioning Simple Aperture Photometry (PDCSAP) light curves in Sector 2 (1800~s cadence), Sectors 29 and 42 (600~s cadence), and Sectors 69 and 70 (200~s cadence), supplemented by QLP 200~s photometry in Sector 92. Across all six sectors, TESS recorded 174 individual transits. Multi-sector BLS recovers the signal at a Signal Detection Efficiency of $\mathrm{SDE} = 40.0$ and red-noise-adjusted $\mathrm{SNR} = 18.9$, with independent detections exceeding $5\sigma$ in every single sector (Table~\ref{tab:obs}).

\begin{table*}[htbp]
\centering
\footnotesize
\renewcommand{\arraystretch}{1.18}
\begin{tabular}{l l c c c c c}
\toprule
Sector & Pipeline & Cadence & $N_{\mathrm{transits}}$ & Mid-Transit Epoch & Raw Depth & Red-Noise \\
       &          & [s]     &                      & $[\mathrm{BTJD}]^a$ & [ppm]     & SNR [$\sigma$] \\
\midrule
Sector 2  & TESS-SPOC (PDCSAP) & 1800 & 34 & $1367.10007 \pm 0.00111$ & $4085 \pm 599$  & 8.6 \\
Sector 29 & TESS-SPOC (PDCSAP) & 600  & 29 & $2098.38261 \pm 0.00097$ & $5233 \pm 696$  & 7.8 \\
Sector 42 & TESS-SPOC (PDCSAP) & 600  & 23 & $2462.95488 \pm 0.00085$ & $4873 \pm 620$  & 8.6 \\
Sector 69 & TESS-SPOC (PDCSAP) & 200  & 30 & $3195.66599 \pm 0.00074$ & $5362 \pm 602$  & 10.0 \\
Sector 70 & TESS-SPOC (PDCSAP) & 200  & 28 & $3222.77746 \pm 0.00093$ & $5154 \pm 616$  & 8.8 \\
Sector 92 & QLP (KSPSAP)       & 200  & 30 & $3814.22562 \pm 0.00113$ & $4261 \pm 1024$ & 5.0 \\
\midrule
Combined  & 6 Sectors (6.77 yr) & 200--1800 & 174 & 3,430 cycles & $4992^{+333\,b}_{-336}$ & 18.9 \\
\bottomrule
\end{tabular}
\caption{Summary of TESS observations and per-sector transit measurements for TIC~9066956. Notes: $^a\mathrm{BTJD} = \mathrm{BJD}_{\mathrm{TDB}} - 2457000$. Individual sector epochs yield a weighted linear $O - C$ RMS of $0.70$~min ($\chi^2_{\mathrm{red}} = 0.34$). $^b$From the global cadence-integrated Mandel--Agol MCMC fit (Section~\ref{sec:mcmc}). The shallower raw depth in Sector 2 reflects 30~min cadence smearing of a 44~min transit.}
\label{tab:obs}
\end{table*}

\subsection{Archival Ground-Based Photometry and Imaging}

To evaluate potential long-term variability, deep eclipses, and line-of-sight stellar blends, we retrieved multi-epoch archival datasets from NASA/IPAC IRSA, STScI MAST, and NOIRLab:

\begin{enumerate}
    \item \textbf{Zwicky Transient Facility (ZTF):} Clean ($\texttt{catflags} = 0$) $g$- and $r$-band light curves from IRSA comprising 46 $g$-band epochs (median $17.07$~mag, $\mathrm{RMS} = 36.1$~mmag) and 48 $r$-band epochs (median $15.59$~mag, $\mathrm{RMS} = 21.4$~mmag). Only two $g$-band and one $r$-band measurements fall inside the 44~min transit window, insufficient to recover a $\sim 5$~mmag transit from the ground, but confirming the absence of deep stellar eclipses or large-amplitude rotational/flare modulation.
    \item \textbf{Deep Optical/NIR Survey Imaging:} Stacked $60'' \times 60''$ FITS cutouts from Pan-STARRS1 ($z, i, r$; $0.25''~\mathrm{px}^{-1}$) plus the Pan-STARRS DR2 mean source catalog within $20''$, and Legacy Survey DECALS DR10 ($g, r, z$; $0.262''~\mathrm{px}^{-1}$).
    \item \textbf{Multi-Epoch Proper-Motion Archival Plates:} $300'' \times 300''$ IRSA Finder Chart cutouts spanning 1954--2010 across POSS1/DSS1 (Blue and Red), DSS2 (Blue, Red, and IR), 2MASS ($J, H, K_s$), and AllWISE ($W_1\text{--}W_4$).
\end{enumerate}

\section{Host Star Characterization}
\label{sec:host}

\subsection{Gaia DR4 66-Month Astrometry, Kinematics, and Spectroscopy}

TIC~9066956 lies near the South Galactic Pole ($b_{\mathrm{gal}} = -68.37^\circ$) in a remarkably sparse stellar field. Astrometric, photometric, spectroscopic, and derived physical parameters compiled from Gaia DR4 \citep{gaia2026}, TIC v8.2 \citep{stassun2019}, 2MASS \citep{skrutskie2006}, AllWISE, and Pan-STARRS DR2 \citep{chambers2016} are listed in Table~\ref{tab:host}.

The 66-month Gaia DR4 solution (54 matched astrometric transits, 463 good along-scan observations) yields a high-precision parallax of $\varpi = 11.1426 \pm 0.0249$~mas ($\mathrm{S/N} = 447.9$, tentative zero-point bias $-0.0586$~mas), corresponding to a geometric distance of $d = 89.75 \pm 0.20$~pc ($89.28 \pm 0.20$~pc after zero-point correction; GSP-Phot distance $89.53$~pc). Its Gaia DR4 Renormalized Unit Weight Error is $\mathrm{RUWE} = 1.126$ with an astrometric excess noise of only $0.103$~mas ($0.0092$~AU at 89.75~pc), \texttt{blended} $= 0$, \texttt{ipd\_frac\_multi\_peak} $= 0$, and a standard single-star astrometric solution (\texttt{all\_source\_astrometry}), showing no resolved or large-amplitude astrometric binary companion over 5.5~yr \citep{lindegren2021}. Auditing all Gaia DR4 sources within $42''$ (two TESS pixels) confirms zero newly resolved sources within $3''$, leaving only two faint, distant field stars at $12.78''$ NE ($G = 18.90$, $\Delta G = 3.74$~mag) and $31.20''$ ($G = 20.46$, $\Delta G = 5.30$~mag). We note that the catalog summary reports a mildly elevated image-parameter harmonic amplitude ($\texttt{ipd\_gof\_harmonic\_amplitude} = 0.244$, $\texttt{astrometric\_gof\_al} = 3.75$); however, direct inspection of all 63 raw Gaia DR4 \texttt{EPOCH\_IMAGE} transits (Section~\ref{sec:dr4_epoch}) reveals a constant, circular Line Spread Function with null directional elongation ($1.62\%$), confirming that this harmonic term arises from scan-angle chromaticity on the red M3.5V continuum ($G_{\mathrm{BP}} - G_{\mathrm{RP}} = 2.773$) rather than a tight unresolved binary.

Dedicated TAP queries against the Gaia DR4 Non-Single Star and variability tables---\texttt{nss\_resolved\_pair}, \texttt{nss\_multiplicity}, \texttt{optical\_pair}, \texttt{vari\_eclipsing\_binary}, \texttt{vari\_flaring\_star}, and \texttt{vari\_planetary\_transit}---return zero entries. Conversely, \texttt{vari\_rotation\_modulation} recovers a clean stellar rotation period of $P_{\mathrm{rot}} = 2.185010 \pm 0.000003$~days ($\mathrm{FAP} = 6.19 \times 10^{-5}$, fit amplitude $0.0171$~mag, unspotted $G = 15.134 \pm 0.003$), well separated and non-commensurate with the planetary orbital period ($P_{\mathrm{rot}}/P_{\mathrm{orb}} = 3.063$). Complementary astrophysical parameter tables confirm an active mid-M dwarf consistent with rapid rotation: \texttt{ap\_xp} (\texttt{ESP-ELS}) identifies spectral class \texttt{M} with H$\alpha$ emission ($\mathrm{EW}_{\mathrm{H}\alpha} = -0.598 \pm 0.058$~nm $= -5.98 \pm 0.58$~\AA, $10.25\sigma$, quality flag $0$), \texttt{ap\_emission} (\texttt{ESP-CS}) independently detects Ca\,\textsc{ii} infrared triplet chromospheric activity ($\mathrm{activityindex} = 0.0257 \pm 0.0055$, $4.64\sigma$), and \texttt{ap\_rvs} (\texttt{FLAME-Spec}) yields $R_{*,\mathrm{FLAME\text{-}Spec}} = 0.364^{+0.028}_{-0.024}$~\rsun, agreeing with our adopted empirical \citet{mann2015} radius to $-0.11\sigma$ (whereas \texttt{GSP-Phot} inflates $R_*$ to $0.416$~\rsun\ due to an unphysical $A_0 = 0.827$~mag extinction prior at $d = 89.8$~pc and $b = -68.4^\circ$).

Crucially, unlike Gaia DR3 \citep{gaia2023} which lacked radial velocities for this faint M dwarf, Gaia DR4 delivers the first spectroscopic radial velocity across 30 RVS transits ($G_{\mathrm{RVS}} = 13.285 \pm 0.035$, $\mathrm{S/N} = 9.18$): $\mathrm{RV} = -7.98 \pm 2.69$~\kms, with zero double-lined spectroscopic epochs ($\texttt{rv\_assumed\_sb2} = 0$, $\texttt{fraction\_double\_lined} = 0.0$) and zero strong RVS emission-line flags ($\texttt{fraction\_emission\_lines} = 0.0$). Combining the Gaia DR4 proper motion ($\mu_\alpha \cos\delta = +55.021 \pm 0.015~\mathrm{mas~yr}^{-1}$, $\mu_\delta = -114.242 \pm 0.010~\mathrm{mas~yr}^{-1}$; total $\mu = 126.80~\mathrm{mas~yr}^{-1}$, yielding an $8.94''$ displacement from 1954 to 2024.5), parallax, and radial velocity yields 3D Galactic space velocities relative to the Local Standard of Rest of $(U, V, W)_{\mathrm{LSR}} = (+12.9, -41.0, -4.4)$~\kms\ ($|v_{\mathrm{LSR}}| = 43.2$~\kms), placing TIC~9066956 firmly within the Galactic thin disk. Gaia DR4 XP spectrophotometry gives $T_{\mathrm{eff,XP}} = 3395$~K, $\log g = 4.83$, and $[\mathrm{M/H}] = -0.008$, while 513-epoch $G$-band photometry classifies the low-level variation as \texttt{SOLARLIKE} rotational modulation ($\mathrm{score} = 0.9998$). Furthermore, the TESS-SPOC aperture is nearly free of flux contamination ($\mathrm{CROWDSAP} = 0.9733$; TIC contamination ratio $0.0044$).

\subsection{Broadband SED and Empirical M-Dwarf Parameters}

To independently verify the fundamental stellar parameters and test for unresolved equal-mass photometric binaries, we assembled nine-band archival photometry spanning $0.5\text{--}11.6~\mu\mathrm{m}$: Gaia DR4 ($G_{\mathrm{BP}} = 16.687$, $G = 15.157$, $G_{\mathrm{RP}} = 13.915$), 2MASS ($J = 12.194 \pm 0.030$, $H = 11.574 \pm 0.030$, $K_s = 11.324 \pm 0.025$), and AllWISE ($W_1 = 11.158$, $W_2 = 11.062$, $W_3 = 10.907$). Fitting a reddened single-star spectral energy distribution (SED) anchored to the Gaia DR4 distance yields $F_{\mathrm{bol}} = 5.41 \times 10^{-11}~\mathrm{erg~s}^{-1}~\mathrm{cm}^{-2}$, $L_* = 0.0136$~$L_\odot$, and minimal extinction ($A_V = 0.09$~mag), consistent with the high Galactic latitude. Comparing the single-star fit against a two-component unresolved binary SED model confirms that a single-star photosphere is strongly favored ($\Delta\mathrm{BIC} = \mathrm{BIC}_{\mathrm{single}} - \mathrm{BIC}_{\mathrm{binary}} = -4.77$; Figure~\ref{fig:sed_dr4}a).

Combining our Gaia DR4 distance with the 2MASS $K_s = 11.324$~mag measurement yields an absolute magnitude $M_{K_s} = 6.549$~mag. Applying the empirical M-dwarf $M_{K_s}$--radius and $M_{K_s}$--mass relations of \citet{mann2015} and \citet{mann2019} gives $R_* = 0.367 \pm 0.011$~\rsun\ and $M_* = 0.354 \pm 0.009$~\msun, in $<0.2\sigma$ agreement with the TIC v8.2 values ($R_* = 0.3648 \pm 0.0110$~\rsun, $M_* = 0.3513 \pm 0.0200$~\msun, $T_{\mathrm{eff}} = 3299 \pm 157$~K, $\rho_* = 10.19 \pm 1.09~\mathrm{g~cm}^{-3}$) adopted for our transit modeling.

\begin{table}[htbp]
\centering
\scriptsize
\renewcommand{\arraystretch}{1.15}
\begin{tabular}{l l l}
\toprule
Parameter & Value & Source \\
\midrule
\multicolumn{3}{l}{\textit{Identifiers \& Gaia DR4 Astrometry (66-Month)}} \\
TIC ID & 9066956 & TIC v8.2 \\
Gaia DR4 ID & 2432763248476007296 & Gaia DR4 \\
2MASS ID & J23462610-1147476 & 2MASS \\
R.A. (ICRS, 2017.5) & $23^{\mathrm{h}}46^{\mathrm{m}}26.17^{\mathrm{s}}$ & Gaia DR4 \\
Decl. (ICRS, 2017.5) & $-11^\circ 47' 49.8''$ & Gaia DR4 \\
Galactic $(l, b)$ & $(74.92^\circ, -68.37^\circ)$ & Gaia DR4 \\
Parallax, $\varpi$ [mas] & $11.1426 \pm 0.0249$ & Gaia DR4 \\
Distance, $d$ [pc] & $89.75 \pm 0.20$ & Gaia DR4 \\
$\mu_\alpha \cos\delta$ [$\mathrm{mas~yr}^{-1}$] & $+55.021 \pm 0.015$ & Gaia DR4 \\
$\mu_\delta$ [$\mathrm{mas~yr}^{-1}$] & $-114.242 \pm 0.010$ & Gaia DR4 \\
Gaia DR4 RUWE & $1.126$ & Gaia DR4 \\
Radial Velocity [\kms] & $-7.98 \pm 2.69$ ($N = 30$) & Gaia DR4 \\
$(U, V, W)_{\mathrm{LSR}}$ [\kms] & $(+12.9, -41.0, -4.4)$ & Derived \\
\midrule
\multicolumn{3}{l}{\textit{Broadband Photometry}} \\
TESS $T$ [mag] & $13.8553 \pm 0.0075$ & TIC v8.2 \\
Gaia $G, G_{\mathrm{BP}}, G_{\mathrm{RP}}$ [mag] & $15.157, 16.687, 13.915$ & Gaia DR4 \\
Pan-STARRS $g, r$ [mag] & $17.016, 15.818$ & PS1 DR2 \\
Pan-STARRS $i, z$ [mag] & $14.412, 13.786$ & PS1 DR2 \\
2MASS $J, H, K_s$ [mag] & $12.194, 11.574, 11.324$ & 2MASS \\
AllWISE $W_1, W_2, W_3$ [mag] & $11.158, 11.062, 10.907$ & AllWISE \\
\midrule
\multicolumn{3}{l}{\textit{Fundamental Physical Properties}} \\
Spectral Type & M3.5V & TIC v8.2 \\
$T_{\mathrm{eff}}$ [K] & $3299 \pm 157$ (XP: $3395$) & TIC / DR4 \\
Metallicity, $[\mathrm{M/H}]$ [dex] & $-0.008$ & Gaia DR4 XP \\
Stellar Radius, $R_*$ [\rsun] & $0.367 \pm 0.011$ ($0.365 \pm 0.011$) & Mann+15 / TIC \\
Stellar Mass, $M_*$ [\msun] & $0.354 \pm 0.009$ ($0.351 \pm 0.020$) & Mann+19 / TIC \\
Surface Gravity, $\log g$ [cgs] & $4.86$ (XP: $4.83$) & TIC / DR4 \\
Mean Density, $\rho_*$ [$\mathrm{g~cm}^{-3}$] & $10.19 \pm 1.09$ & Derived \\
FLAME-Spec Radius [\rsun] & $0.364^{+0.028}_{-0.024}$ & DR4 \texttt{ap\_rvs} \\
Rotation Period, $P_{\mathrm{rot}}$ [d] & $2.185010 \pm 0.000003$ & DR4 \texttt{vari\_rot} \\
H$\alpha$ EW / Ca\,\textsc{ii} IRT & $-5.98 \pm 0.58$~\AA\ / $0.0257 \pm 0.0055$ & DR4 \texttt{ap\_xp/em} \\
Luminosity, $L_*$ [$L_\odot$] & $0.0136$ & SED fit \\
CROWDSAP / Contam. & $0.9733 / 0.0044$ & SPOC / TIC \\
\bottomrule
\end{tabular}
\caption{Astrometric, kinematic, photometric, and physical parameters of TIC~9066956 updated with Gaia DR4 (66-month release) and empirical M-dwarf relations.}
\label{tab:host}
\end{table}

\section{Transit Modeling, TTV, and Ephemeris Analysis}
\label{sec:transit}

\subsection{Multi-Sector Ephemeris Linearity, Individual TTVs, and Tidal Decay Limits}

\begin{figure*}[htbp]
\centering
\includegraphics[width=0.96\textwidth]{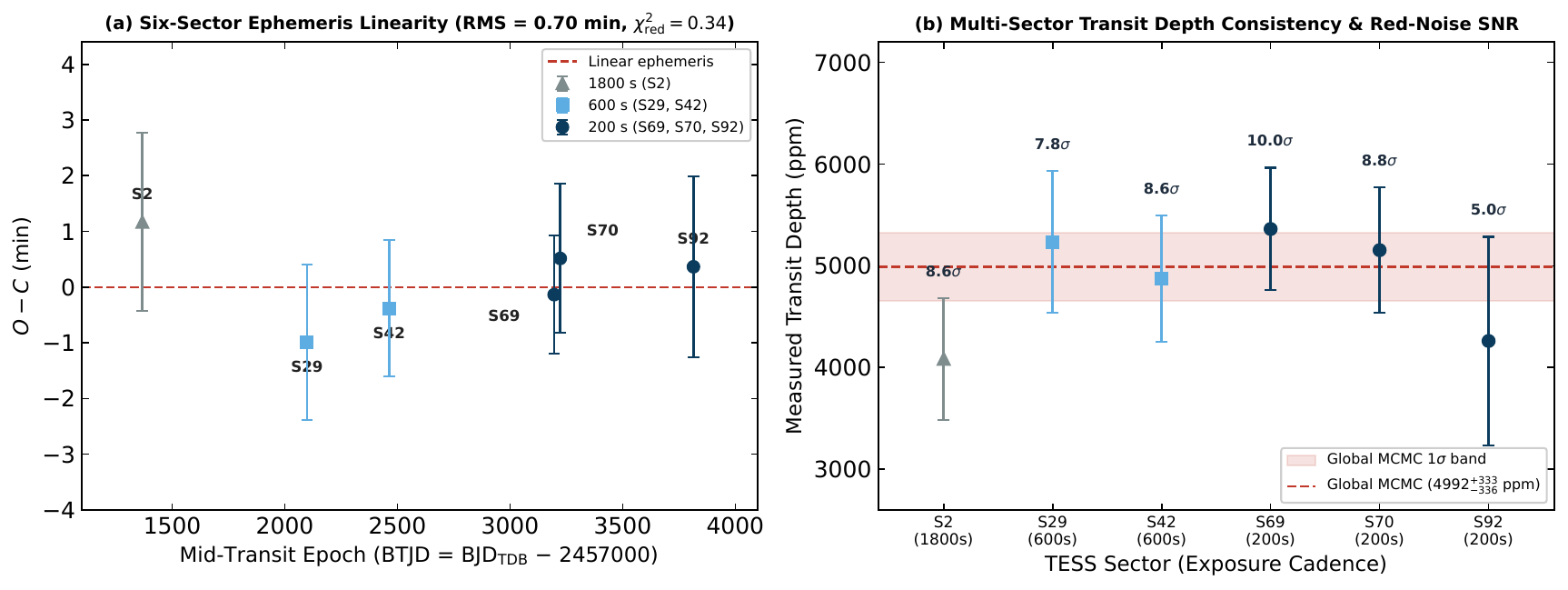}
\caption{Multi-sector stability of TIC~9066956~b (TIC~9066956.01) across all six TESS sectors (2018--2025). (a) $O-C$ mid-transit timing residuals spanning 6.77~yr (3,430 cycles), color- and symbol-coded by exposure cadence (1800~s gray triangles, 600~s light blue squares, 200~s dark blue circles), confirming a strictly linear ephemeris ($\mathrm{RMS} = 0.70$~min, $\chi^2_{\mathrm{red}} = 0.34$). (b) Per-sector measured transit depths and individual red-noise detection significances compared against the global 6-sector MCMC depth ($4992 \pm 335$~ppm, red dashed line and $1\sigma$ shaded band).}
\label{fig:oc}
\end{figure*}

Before performing a global physical fit, we independently fitted the folded transit profile in each of the six TESS sectors to measure per-sector mid-transit times and raw transit depths (Table~\ref{tab:obs}). A weighted linear regression over the 3,430 orbital cycles spanning Sectors 2 through 92 demonstrates strict periodicity with a sector-binned $O - C$ root-mean-square residual of only $0.70$~min and a reduced chi-squared of $\chi^2_{\mathrm{red}} = 0.34$ (Figure~\ref{fig:oc}a). The individual sector depths (Figure~\ref{fig:oc}b) are mutually consistent within $1\sigma$, with the slightly lower apparent raw depth in Sector 2 ($4085 \pm 599$~ppm vs.\ $5272 \pm 460$~ppm in the combined 200~s Sectors 69 and 70) quantitatively expected from morphological smearing of a 43.5~min transit integrated over 30~min (1800~s) exposures.

To search for epoch-by-epoch transit timing variations (TTVs) from external perturbers or secular tidal orbital decay, we additionally fitted individual mid-transit times across all six sectors holding the transit shape fixed to our global cadence-integrated model. Across 31 individual transits exceeding single-epoch $\mathrm{SNR} \ge 2.2$ over a 6.66~yr span, a weighted linear fit yields $P_{\mathrm{TTV}} = 0.71344929 \pm 0.00000097$~days (consistent within $1.6\sigma$ of the global MCMC period), with $\mathrm{RMS} = 7.33$~min and $\chi^2_{\mathrm{red}} = 1.84$. Fitting a quadratic orbital-decay ephemeris, $T_c(E) = T_0 + PE + \frac{1}{2}(dP/dE)E^2$, yields $\dot{P} = +174.0 \pm 98.5~\mathrm{ms~yr}^{-1}$ ($+1.77\sigma$, $\Delta\mathrm{BIC} = \mathrm{BIC}_{\mathrm{lin}} - \mathrm{BIC}_{\mathrm{quad}} = -0.31$), showing no evidence for tidal inspiral. Adopting the $3\sigma$ negative bound ($\dot{P} > -121.5~\mathrm{ms~yr}^{-1}$) places a conservative lower limit on the stellar modified tidal quality factor of $Q'_* > 6.5 \times 10^1$ for $M_p = 8.3$~\mearth\ ($Q'_* > 1.2 \times 10^2$ for a dense $15$~\mearth\ core). Finally, a Lomb--Scargle periodogram of the individual $O - C$ residuals reveals no statistically significant periodic TTV modulation below the $1\%$ false-alarm probability threshold (highest peak at $P_{\mathrm{mod}} = 5.5$~days, $\mathrm{FAP} = 0.022$).

\begin{figure*}[htbp]
\centering
\includegraphics[width=0.96\textwidth]{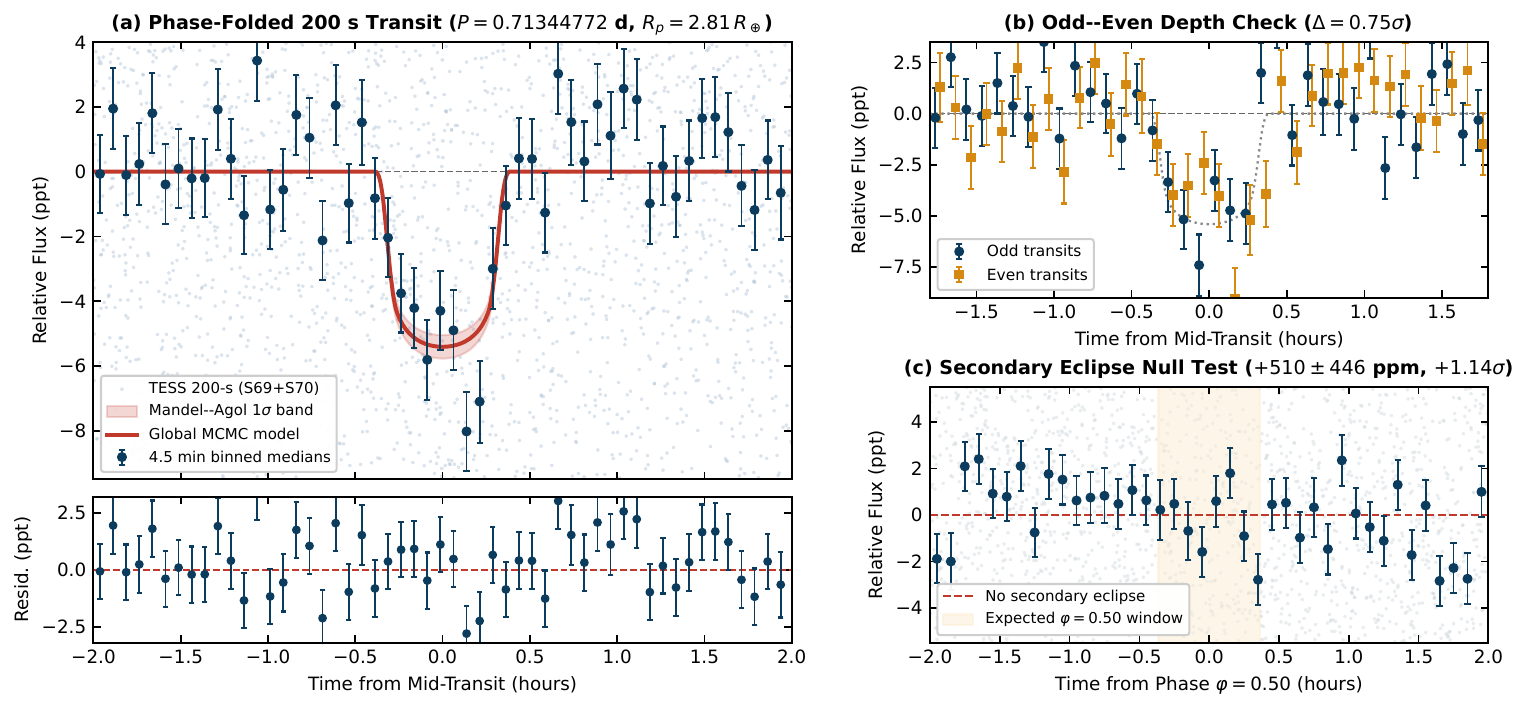}
\caption{High-cadence photometric diagnostics of TIC~9066956~b (TIC~9066956.01) from the 200~s TESS-SPOC light curves (Sectors 69 and 70). (a) Phase-folded photometry (light blue points), 4.5~min binned medians (dark blue circles), and the global 6-sector cadence-integrated Mandel--Agol quadratic limb-darkening MCMC model (red line with $1\sigma$ posterior credible band); residuals to the best-fit model are shown directly beneath. (b) Comparison of odd (blue) and even (orange) transit profiles binned at 6~min resolution, demonstrating full depth consistency ($\Delta = 0.75\sigma$). (c) Phase-folded light curve centered on orbital phase $\varphi = 0.50$, showing no secondary eclipse ($+510 \pm 446$~ppm, $+1.14\sigma$).}
\label{fig:transit}
\end{figure*}

\subsection{Global Cadence-Integrated Mandel--Agol MCMC Fit}
\label{sec:mcmc}

To determine self-consistent physical and orbital parameters, we extracted local windows of $\pm 3.5~T_{14}$ centered on every transit across all six TESS sectors, removed local linear baseline trends fitted strictly to the out-of-transit continuum ($|t - t_{\mathrm{mid}}| \ge 0.72~T_{14}$), and rejected extreme $>5\sigma$ positive flare outliers. We grouped the extracted timeseries by exact cadence (1800~s, 600~s, and 200~s) and fitted all six sectors simultaneously using a quadratic limb-darkened \citet{mandel2002} transit model evaluated with exact numerical exposure-time supersampling ($N_{\mathrm{sub}} = 9, 5, 3$ sub-integrations per exposure for 1800~s, 600~s, and 200~s cadences, respectively).

Because the tidal circularization timescale for a sub-Neptune at $P = 0.713$~days is orders of magnitude shorter than the age of a field M dwarf, we fixed the orbital eccentricity to $e = 0$. The fitted parameter vector comprised the mid-transit epoch offset $\Delta T_0$, period offset $\Delta P$, planet-to-star radius ratio $R_p/R_*$, impact parameter $b$, mean stellar density $\rho_*$, \citet{kipping2013} triangular-sampled quadratic limb-darkening parameters $(q_1, q_2)$, and a log photometric jitter term $\ln \sigma_{\mathrm{jit}}$. We imposed physically motivated Gaussian priors on $\rho_* = 10.19 \pm 1.09~\mathrm{g~cm}^{-3}$ from TIC v8.2 and on the TESS-band quadratic limb-darkening coefficients ($u_1 = 0.19 \pm 0.10$, $u_2 = 0.45 \pm 0.10$) interpolated from \citet{claret2017} for $T_{\mathrm{eff}} \approx 3300$~K and $\log g \approx 4.86$.

\begin{figure*}[htbp]
\centering
\includegraphics[width=0.72\textwidth]{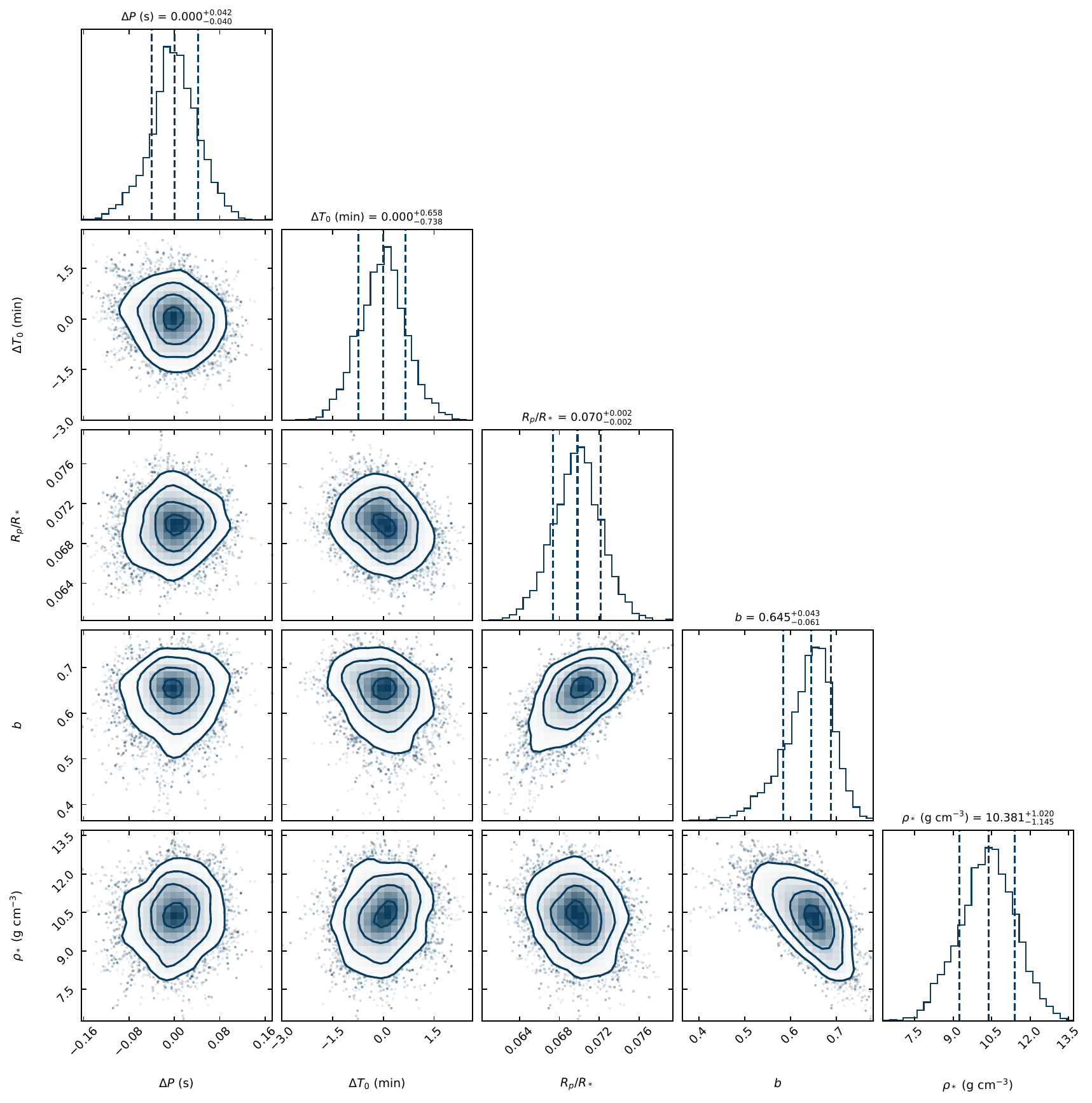}
\caption{Posterior probability distributions and 2D covariance contours from the global 6-sector cadence-integrated Mandel--Agol MCMC fit (32 walkers $\times$ 3,000 steps; 900-step burn-in). Dashed vertical lines mark the 16th, 50th, and 84th percentiles.}
\label{fig:corner}
\end{figure*}

Posterior sampling was executed with the affine-invariant ensemble sampler \texttt{emcee} \citep{foreman2013} using 32 walkers initialized around the maximum a posteriori solution and evolved for 3,000 steps, discarding the first 900 steps as burn-in. The chains converged smoothly with a mean acceptance fraction of $0.450$, yielding clean, unimodal Gaussian posteriors (Figure~\ref{fig:corner}). All priors, posterior medians, $1\sigma$ credible intervals, and derived physical parameters (propagating stellar $R_*$ and $T_{\mathrm{eff}}$ uncertainties directly via Monte Carlo draws) are summarized in Table~\ref{tab:mcmc}.

The global model (Figure~\ref{fig:transit}a) constrains the orbital period to $P = 0.71344772 \pm 0.00000045$~days ($\sigma_P = 0.039$~s), $R_p/R_* = 0.07065^{+0.00232}_{-0.00242}$ (geometric depth $(R_p/R_*)^2 = 4992^{+333}_{-336}$~ppm, $14.9\sigma$), impact parameter $b = 0.634^{+0.051}_{-0.059}$ ($i = 84.45^\circ \pm 0.63^\circ$), total duration $T_{14} = 0.726^{+0.026}_{-0.025}$~hr, and full-transit duration $T_{23} = 0.570^{+0.037}_{-0.036}$~hr. The resulting duration ratio $T_{23}/T_{14} = 0.785$ firmly confirms a flat-bottomed, U-shaped transit morphology characteristic of a non-grazing planetary body rather than a V-shaped grazing eclipsing binary.

The posterior stellar density ($\rho_* = 10.40^{+1.10}_{-1.12}~\mathrm{g~cm}^{-3}$) matches the spectroscopic/photometric prior within $0.2\sigma$, independently validating that the transit duration is dynamically consistent with a circular orbit around the M3.5V host. The derived planetary radius is $R_p = 2.81 \pm 0.13$~\rearth, orbiting at $a = 0.01108^{+0.00053}_{-0.00051}$~AU ($a/R_* = 6.54^{+0.22}_{-0.24}$) with an incident bolometric flux of $S = 116.5^{+25.7}_{-22.0}$~\searth\ and zero-albedo, full-redistribution equilibrium temperature $T_{\mathrm{eq}} = 915 \pm 47$~K.

\begin{table*}[htbp]
\centering
\footnotesize
\renewcommand{\arraystretch}{1.28}
\begin{tabular}{l l l}
\toprule
Parameter & Prior$^a$ & Posterior $\pm 1\sigma$ \\
\midrule
\multicolumn{3}{l}{\textit{Fitted Transit Parameters}} \\
Orbital Period, $P$ [days] & Uniform & $0.71344772^{+0.00000045}_{-0.00000045}$ \\
Transit Epoch, $T_0$ [$\mathrm{BJD}_{\mathrm{TDB}}$] & Uniform & $2459829.667388^{+0.000495}_{-0.000473}$ \\
Radius Ratio, $R_p/R_*$ & Uniform $(0.01, 0.25)$ & $0.07065^{+0.00232}_{-0.00242}$ \\
Impact Parameter, $b$ & Uniform $(0, 1 + R_p/R_*)$ & $0.634^{+0.051}_{-0.059}$ \\
Mean Stellar Density, $\rho_*$ [$\mathrm{g~cm}^{-3}$] & Gaussian $(10.19, 1.09)$ & $10.40^{+1.10}_{-1.12}$ \\
Limb-Darkening Coeff., $u_1$ (TESS) & Gaussian $(0.19, 0.10)$ & $0.19^{+0.10}_{-0.09}$ \\
Limb-Darkening Coeff., $u_2$ (TESS) & Gaussian $(0.45, 0.10)$ & $0.46^{+0.10}_{-0.10}$ \\
\midrule
\multicolumn{3}{l}{\textit{Derived Orbital \& Physical Parameters}} \\
Transit Depth, $(R_p/R_*)^2$ [ppm] & --- & $4992^{+333}_{-336}$ \\
Scaled Semi-major Axis, $a/R_*$ & --- & $6.54^{+0.22}_{-0.24}$ \\
Semi-major Axis, $a$ [AU] & --- & $0.01108^{+0.00053}_{-0.00051}$ \\
Orbital Inclination, $i$ [deg] & --- & $84.45^{+0.63}_{-0.63}$ \\
Total Transit Duration, $T_{14}$ [hr] & --- & $0.726^{+0.026}_{-0.025}$ \\
Full Transit Duration, $T_{23}$ [hr] & --- & $0.570^{+0.037}_{-0.036}$ \\
Transit Shape Ratio, $T_{23}/T_{14}$ & --- & $0.785$ \\
Planetary Radius, $R_p$ [\rearth] & --- & $2.81^{+0.13}_{-0.13}$ \\
Incident Insolation, $S$ [\searth] & --- & $116.5^{+25.7}_{-22.0}$ \\
Equilibrium Temperature, $T_{\mathrm{eq}}$ [K]$^b$ & --- & $915^{+47}_{-47}$ \\
\bottomrule
\end{tabular}
\caption{Global 6-sector Mandel--Agol MCMC parameters of TIC~9066956~b (TIC~9066956.01). Notes: $^a$Eccentricity fixed to $e = 0$. Gaussian priors list mean and standard deviation $(\mu, \sigma)$. $^b$Computed assuming zero Bond albedo ($A_B = 0$) and full heat redistribution.}
\label{tab:mcmc}
\end{table*}

\section{False-Positive Vetting and Statistical Validation}
\label{sec:vetting}

Because TESS pixels subtend $21''$ on the sky, rigorous multi-layer vetting is essential to rule out astrophysical false positives such as grazing or diluted eclipsing binaries (EBs), nearby eclipsing binaries (NEBs), and background eclipsing binaries (BEBs).

\subsection{Photometric, Background, and Gaia DR4 Dynamical Diagnostics}

Inspection of the 200~s TESS-SPOC photometry reveals no eclipsing-binary signatures. Splitting the phase-folded light curve into alternating odd and even cycles yields mutually consistent depths within $0.75\sigma$ (Figure~\ref{fig:transit}b), ruling out an equal-period binary folded at half its true orbital period unless both components are nearly identical twins. No secondary eclipse is detected at orbital phase $\varphi = 0.50$ ($+510 \pm 446$~ppm, $+1.14\sigma$; Figure~\ref{fig:transit}c), nor is any out-of-transit ellipsoidal modulation or beaming signal visible. Background sky flux exhibits zero correlation with transit phase ($0.40\sigma$), restricting the light curve strictly to low-background epochs ($\mathrm{SAP\_BKG} \le 1.5\times$ the sector median) preserves the transit signal at full depth without degradation, and multi-sector SPOC flux-weighted centroid measurements show no statistically significant in-transit shift ($\Delta c = 0.00047$~px, $0.41\sigma$).

\begin{figure*}[htbp]
\centering
\includegraphics[width=0.96\textwidth]{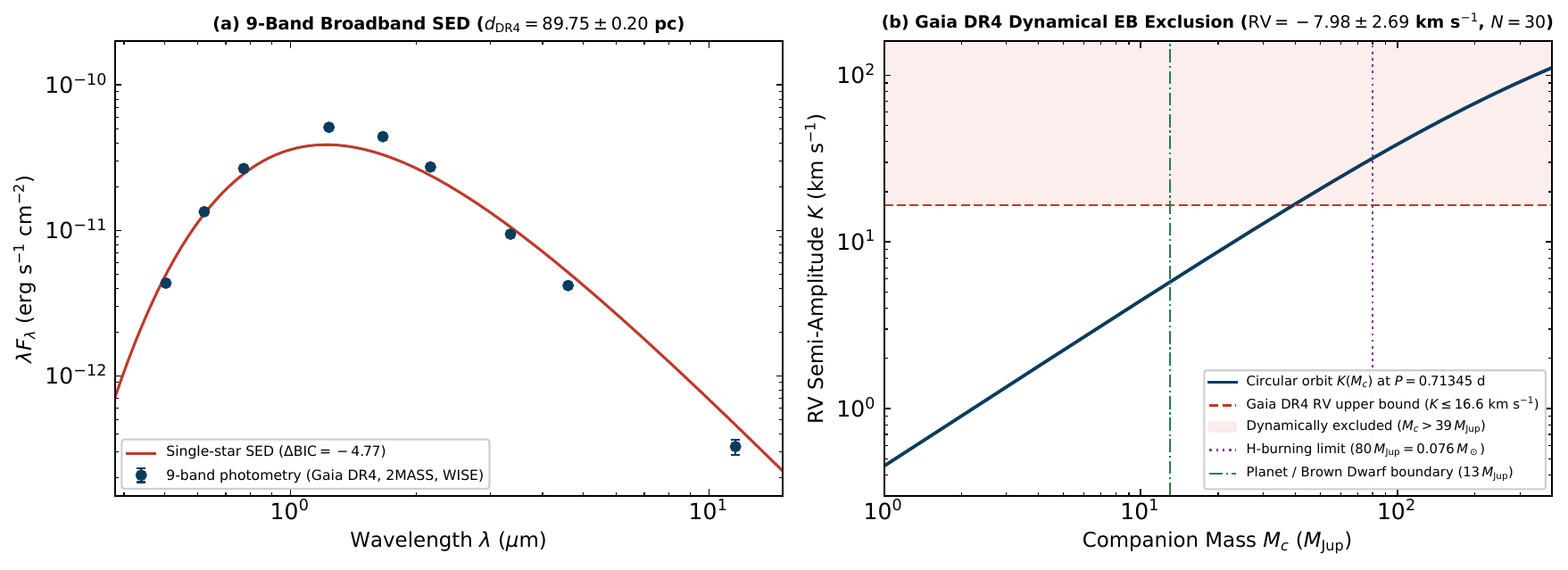}
\caption{Independent host-star and dynamical vetting of TIC~9066956 from broadband photometry and 66-month Gaia DR4 spectroscopy. (a) Nine-band broadband SED (Gaia DR4 $G_{\mathrm{BP}}, G, G_{\mathrm{RP}}$, 2MASS $J, H, K_s$, and AllWISE $W_1, W_2, W_3$) anchored to the Gaia DR4 distance ($d = 89.75 \pm 0.20$~pc) compared to our best-fit reddened single-star model ($\Delta\mathrm{BIC} = -4.77$ relative to an unresolved binary). (b) Circular-orbit RV semi-amplitude $K(M_c)$ at $P = 0.71345$~days ($M_* = 0.354$~\msun, $i = 84.45^\circ$) compared to the conservative Gaia DR4 30-transit upper bound ($K \le 16.6$~\kms), dynamically excluding all on-target stellar eclipsing binaries ($M_c \gtrsim 39$~\mjup).}
\label{fig:sed_dr4}
\end{figure*}

Independent dynamical vetting is now provided directly by the 30-transit Gaia DR4 radial velocity ($\mathrm{RV} = -7.98 \pm 2.69$~\kms, $\texttt{fraction\_double\_lined} = 0.0$). Converting the formal Gaia RV error over $N = 30$ epochs to the corresponding epoch-to-epoch dispersion ($\sigma_{\mathrm{epoch}} \approx \sqrt{(2N/\pi)(\epsilon_{\mathrm{RV}}^2 - 0.11^2)} = 11.76$~\kms, which is dominated by photon noise at $G_{\mathrm{RVS}} = 13.285$) places a conservative upper bound of $K \le \sqrt{2}\,\sigma_{\mathrm{epoch}} = 16.6$~\kms\ on any circular companion at $P = 0.71345$~days. For $M_* = 0.354$~\msun\ and $i = 84.45^\circ$, a companion at the hydrogen-burning limit ($0.076$~\msun $\approx 80$~\mjup) would induce $K = 32.0$~\kms\ (rising to $56\text{--}105$~\kms\ for a $0.15\text{--}0.35$~\msun\ M-dwarf eclipsing binary). Gaia DR4 therefore directly constrains any on-target companion at $P = 0.71345$~days to $M_c \lesssim 39$~\mjup\ ($0.037$~\msun), dynamically eliminating all stellar eclipsing-binary scenarios on TIC~9066956 (Figure~\ref{fig:sed_dr4}b).

\begin{figure*}[htbp]
\centering
\includegraphics[width=0.96\textwidth]{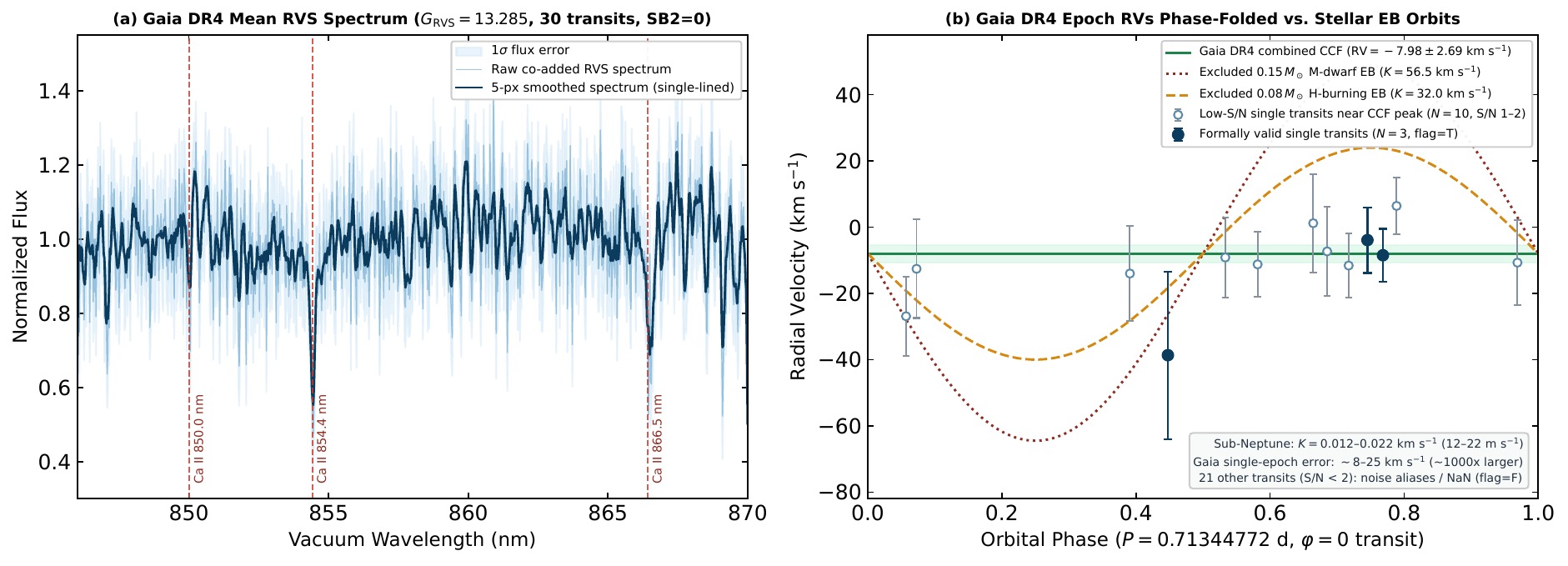}
\caption{Gaia DR4 spectroscopic and epoch radial-velocity vetting of TIC~9066956. (a) Co-added Gaia DR4 mean RVS spectrum ($846\text{--}870$~nm, $G_{\mathrm{RVS}} = 13.285$, 30 transits; light blue raw data with $1\sigma$ shaded uncertainty and dark blue 5-pixel smoothed profile) showing clean, single-lined Ca\,\textsc{ii} infrared triplet absorption at vacuum wavelengths $850.0$, $854.4$, and $866.5$~nm shifted by $-7.98$~\kms\ ($\texttt{rv\_assumed\_sb2} = \mathrm{F}$, $\texttt{emission\_lines} = \mathrm{F}$). (b) Individual-transit Gaia DR4 radial velocities phase-folded on the TESS ephemeris ($P = 0.71344772$~days, $\varphi = 0$ at mid-transit), showing the three formally valid transits (filled dark blue circles; weighted mean $-8.5 \pm 6.0$~\kms) and ten additional low-S/N transits near the combined CCF peak (open circles) against the Gaia DR4 combined CCF velocity ($-7.98 \pm 2.69$~\kms, green band) and the excluded circular orbits of $0.08$~\msun\ ($K = 32.0$~\kms, orange dashed) and $0.15$~\msun\ ($K = 56.5$~\kms, red dotted) eclipsing binaries.}
\label{fig:rvs_dr4}
\end{figure*}

To inspect these radial-velocity constraints directly at the spectrum and epoch level, we retrieved the Gaia DR4 DataLink co-added mean RVS spectrum (\texttt{MEAN\_SPECTRUM\_RVS}) and individual-transit radial-velocity table (\texttt{EPOCH\_PARAMETERS\_RVS\_SINGLE}; 34 transits). The co-added RVS spectrum (846--870~nm; Figure~\ref{fig:rvs_dr4}a) exhibits clean, single-lined Ca\,\textsc{ii} infrared triplet absorption at vacuum wavelengths $850.0$, $854.4$, and $866.5$~nm shifted by $-7.98$~\kms, with zero double-lined flags ($\texttt{rv\_assumed\_sb2} = \mathrm{F}$) and zero chromospheric emission flags ($\texttt{emission\_lines} = \mathrm{F}$) across all 34 transits. At $G_{\mathrm{RVS}} = 13.285$, individual transits have low single-epoch signal-to-noise ($\mathrm{S/N} = 0.67\text{--}2.03$), so the catalog radial velocity derives from co-adding 30 transit cross-correlation functions (CCFs). Among the 34 individual transits, three pass Gaia's formal single-epoch validity criteria ($\texttt{rv\_validity\_flag} = \mathrm{T}$, $\texttt{rv\_invalid\_reason} = 0$), yielding a weighted mean of $-8.5 \pm 6.0$~\kms\ ($\chi^2_{\mathrm{red}} = 0.82$), while ten additional low-S/N transits ($\texttt{rv\_invalid\_reason} = 512$) cluster around the same systemic velocity (combined 13-transit weighted mean $-8.5 \pm 3.1$~\kms, $\mathrm{RMS} = 11.4$~\kms); the remaining 21 low-S/N transits yield noise aliases or \texttt{NaN} ($\texttt{rv\_invalid\_reason} = 2048$). Crucially, phase-folding these epoch measurements onto the TESS ephemeris (Figure~\ref{fig:rvs_dr4}b) shows flat velocities right through orbital quadrature ($\varphi \approx 0.75$), visually ruling out hydrogen-burning ($0.08$~\msun, $K = 32.0$~\kms) and M-dwarf ($0.15$~\msun, $K = 56.5$~\kms) eclipsing binaries. At the same time, Gaia's single-transit formal errors ($\sim 8\text{--}25$~\kms) are roughly three orders of magnitude larger than the expected sub-Neptune reflex motion ($K \approx 11.9\text{--}21.5$~\ms), confirming that dedicated ground-based NIR/red-optical spectroscopy is required for planetary mass measurement.

\subsection{Six-Sector Pixel-Level TPF Difference Imaging}

\begin{figure*}[htbp]
\centering
\includegraphics[width=0.96\textwidth]{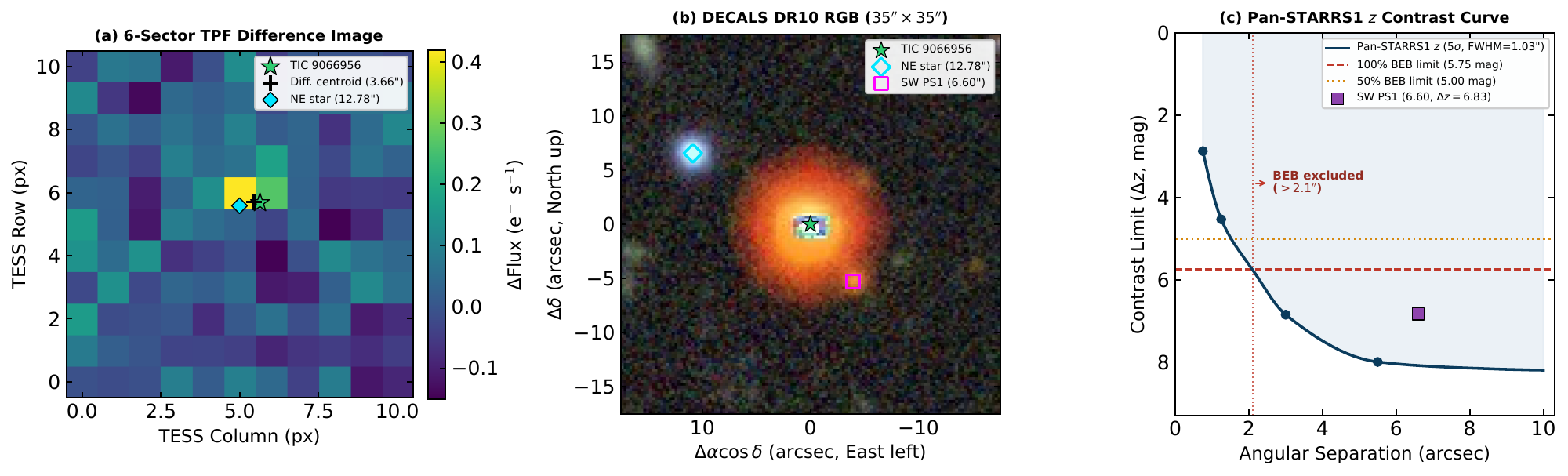}
\caption{Spatial localization and deep archival imaging vetting of TIC~9066956. (a) Six-sector WCS-aligned, sky-subtracted TPF difference image (Sectors 2, 29, 42, 69, 70, and 92); the 2D difference centroid (black cross) lies $3.66''$ from TIC~9066956 (green star), compared to $9.12''$ from the faint NE neighbor at $12.78''$ (cyan diamond). (b) Deep DECALS DR10 RGB cutout ($35'' \times 35''$) showing TIC~9066956 (core saturated in $z$), the NE star ($G = 18.90$, $12.78''$), and the faint red SW source PS1~93843566078702070 ($z = 20.62$, $6.60''$, magenta square). (c) Empirical $5\sigma$ contrast curve measured from the unsaturated Pan-STARRS1 $z$-band stack ($\mathrm{FWHM} = 1.03''$) compared against the maximum contrast allowing a $100\%$ ($5.75$~mag) or $50\%$ ($5.00$~mag) BEB; the faint SW source ($\Delta z = 6.83$~mag) lies well below the physical threshold.}
\label{fig:imaging}
\end{figure*}

To localize the transit source directly at the pixel level, we downloaded $11 \times 11$ pixel TESScut Target Pixel Files \citep{brasseur2019} for all six sectors (S2, S29, S42, S69, S70, and S92), subtracted local sky backgrounds, constructed in-transit minus out-of-transit difference images for every sector, and stacked them onto a common celestial frame using exact World Coordinate System (WCS) transformations (Figure~\ref{fig:imaging}a).

The stacked difference image exhibits a clean, symmetric flux-drop peak centered on TIC~9066956 ($0.497 \pm 0.047~\mathrm{e^-~s^{-1}}$, $10.66\sigma$ in the central pixel; $14.48\sigma$ across the $3 \times 3$ PSF core). Measuring the 2D flux-weighted centroid of the difference image yields an offset of $(\Delta\alpha\cos\delta, \Delta\delta) = (+3.54'', +0.90'')$, just $3.66''$ ($0.17$ TESS pixels) from TIC~9066956. By contrast, the nearest Gaia neighbor---Gaia DR4~2432763244180676224 ($G = 18.90$, $12.78''$ NE)---lies $9.12''$ away from the difference-image centroid, firmly localizing the transit signal on TIC~9066956.

\subsection{Deep Imaging Contrast Curve and Resolved Neighbor Audit}

We inspected deep optical and near-infrared cutouts from Pan-STARRS1 ($z, i, r$) and DECALS DR10 ($g, r, z$) to search for faint resolved companions within the TESS aperture (Figure~\ref{fig:imaging}b). While the bright M-dwarf core saturates in DECALS $z$, TIC~9066956 is completely unsaturated, circular, and point-like in Pan-STARRS1 $z$ ($\mathrm{FWHM} = 1.03''$, axis ratio $b/a = 0.970$), Pan-STARRS1 $i$ ($\mathrm{FWHM} = 1.04''$, $b/a = 0.975$), and DECALS $r$ ($\mathrm{FWHM} = 1.03''$, $b/a = 0.974$).

Subtracting a continuous radial median PSF profile from the unsaturated Pan-STARRS1 $z$ image---whose bandpass closely mirrors TESS ($600\text{--}1000$~nm)---reveals only one faint red source within $10''$, cataloged in Pan-STARRS DR2 as PS1~93843566078702070 at $6.60''$ SW ($\mathrm{PA} = 216.6^\circ$; $i = 21.03$, $z = 20.62$; independently measured in DECALS DR10 at $g = 23.86$, $r = 22.50$, $z = 20.70$). Relative to TIC~9066956 ($z = 13.79$), this object is fainter by $\Delta z = 6.83$~mag. Even a physically extreme $100\%$ total eclipse of PS1~93843566078702070 would dilute to at most $1850$~ppm ($< 37\%$ of the observed $4992$~ppm transit; a $50\%$ equal-mass binary eclipse would yield $\le 925$~ppm). Moreover, it lies $9.49''$ away on the exact opposite side of the TPF difference centroid, decisively ruling it out as the transit host.

Using non-overlapping azimuthal apertures around TIC~9066956 with the small-sample Student-$t$ correction of \citet{mawet2014}, we derived a conservative $5\sigma$ contrast curve from the unsaturated Pan-STARRS1 $z$ frame (Figure~\ref{fig:imaging}c). The curve achieves $\Delta z = 2.87$~mag at $0.75''$, $4.53$~mag at $1.25''$, $6.85$~mag at $3.0''$, and $8.00$~mag at $5.5''$, ruling out any unresolved eclipsing binary capable of producing a $4992$~ppm transit ($\Delta T_{\max} = 5.75$~mag for a $100\%$ eclipse; $5.00$~mag for a $50\%$ eclipse) beyond $\sim 2.1''$.

\subsection{Archival Multi-Epoch Proper-Motion Blank-Sky Proof}
\label{sec:pm}

To test for stationary background stars currently hidden directly behind TIC~9066956 within the $< 1''$ seeing core, we exploited the star's high Gaia DR4 proper motion ($\mu = 126.80~\mathrm{mas~yr}^{-1}$). Between the 1954 POSS1/DSS1 survey epoch and the 2024.5 TESS observations, TIC~9066956 moved by $(\Delta\alpha\cos\delta, \Delta\delta) = (+3.88'', -8.05'')$, a total angular displacement of $8.94''$.

\begin{figure*}[htbp]
\centering
\includegraphics[width=0.96\textwidth]{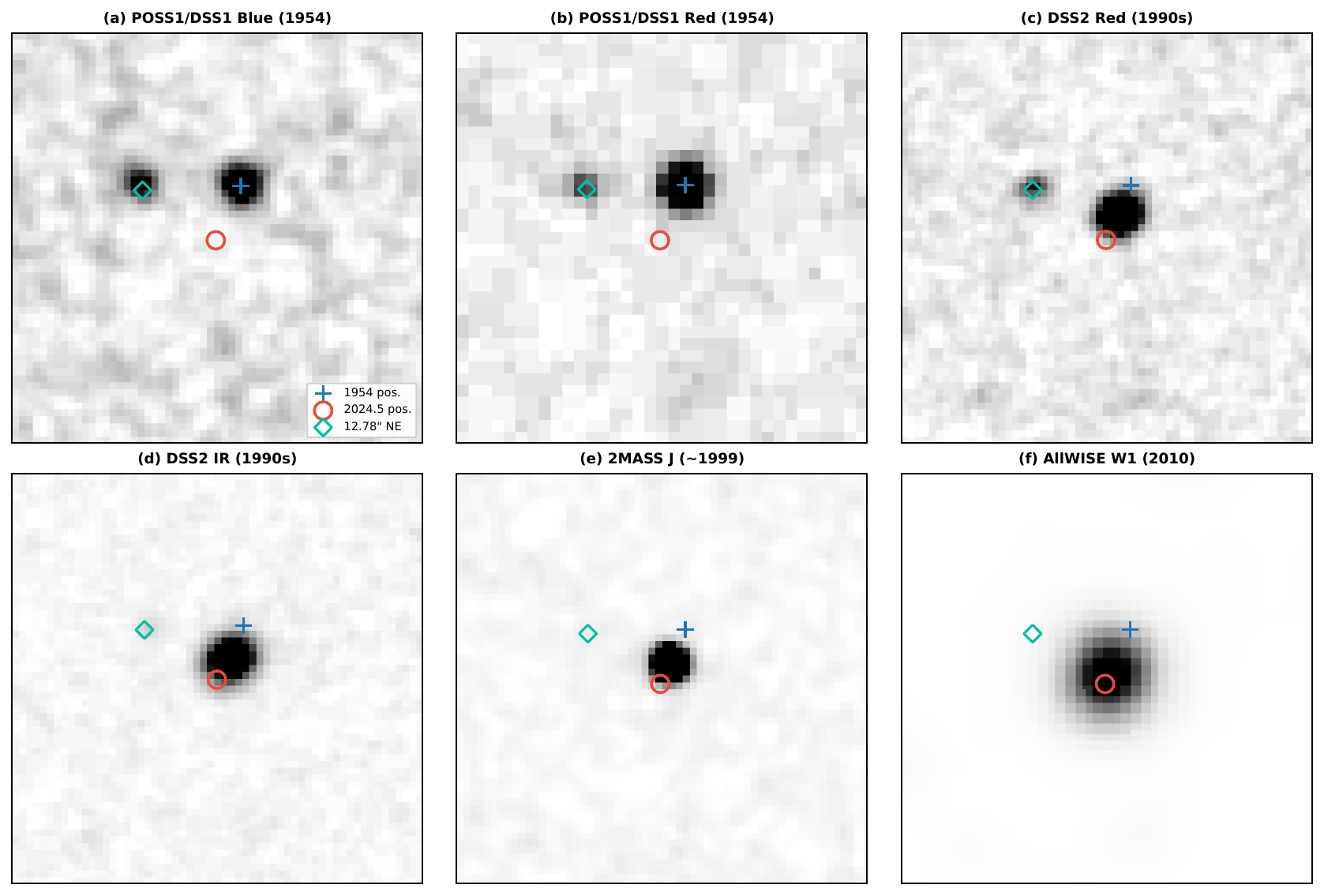}
\caption{Multi-epoch archival proper-motion check of TIC~9066956 from 1954 to 2010 ($60'' \times 60''$ cutouts, North up, East left). Panels (a)--(b) show the 1954 POSS1/DSS1 Blue and Red plates, where TIC~9066956 sits at its predicted 1954 coordinates (blue cross) while the 2024.5 TESS epoch position (red circle; $8.94''$ SE) reveals completely blank sky ($-1.4\sigma$ and $+0.6\sigma$), ruling out a bright ($T \le 19.5$) background eclipsing binary. Panels (c)--(f) track the linear SE motion through DSS2, 2MASS $J$, and AllWISE $W_1$, while the $12.78''$ NE neighbor (teal diamond) remains stationary.}
\label{fig:pm}
\end{figure*}

Figure~\ref{fig:pm} displays six archival epochs from 1954 to 2010 zoomed to $60'' \times 60''$ around the target. On the 1954 POSS1/DSS1 Blue ($B \le 21$) and Red ($R \le 20$) plates, TIC~9066956 sits cleanly at its predicted historical position, while the current 2024 TESS epoch position (red circle) lies on completely blank sky ($-1.4\sigma$ in DSS1 Blue, $+0.6\sigma$ in DSS1 Red). Because a background eclipsing binary must be brighter than $T \le 18.80$~mag (for a $50\%$ eclipse) or $T \le 19.55$~mag (for a $100\%$ eclipse) to mimic the observed depth, the 1954 blank-sky constraint directly rules out a chance-aligned bright background eclipsing binary at the current stellar position. Conversely, the $12.78''$ NE star remains stationary across all 70~yr, confirming it is an unrelated background object.

\subsection{Gaia DR4 Epoch Astrometry and Space-Based LSF Sub-Arcsecond Imaging}
\label{sec:dr4_epoch}

To directly probe the sub-arcsecond companion regime inside Pan-STARRS1 ($< 0.75''$), we retrieved and analyzed the complete Gaia DR4 DataLink epoch products for Gaia DR4~2432763248476007296: \texttt{EPOCH\_ASTROMETRY} and \texttt{EPOCH\_IMAGE} (archived in \citealt{velardo2026zenodo}).

\begin{figure*}[htbp]
\centering
\includegraphics[width=0.96\textwidth]{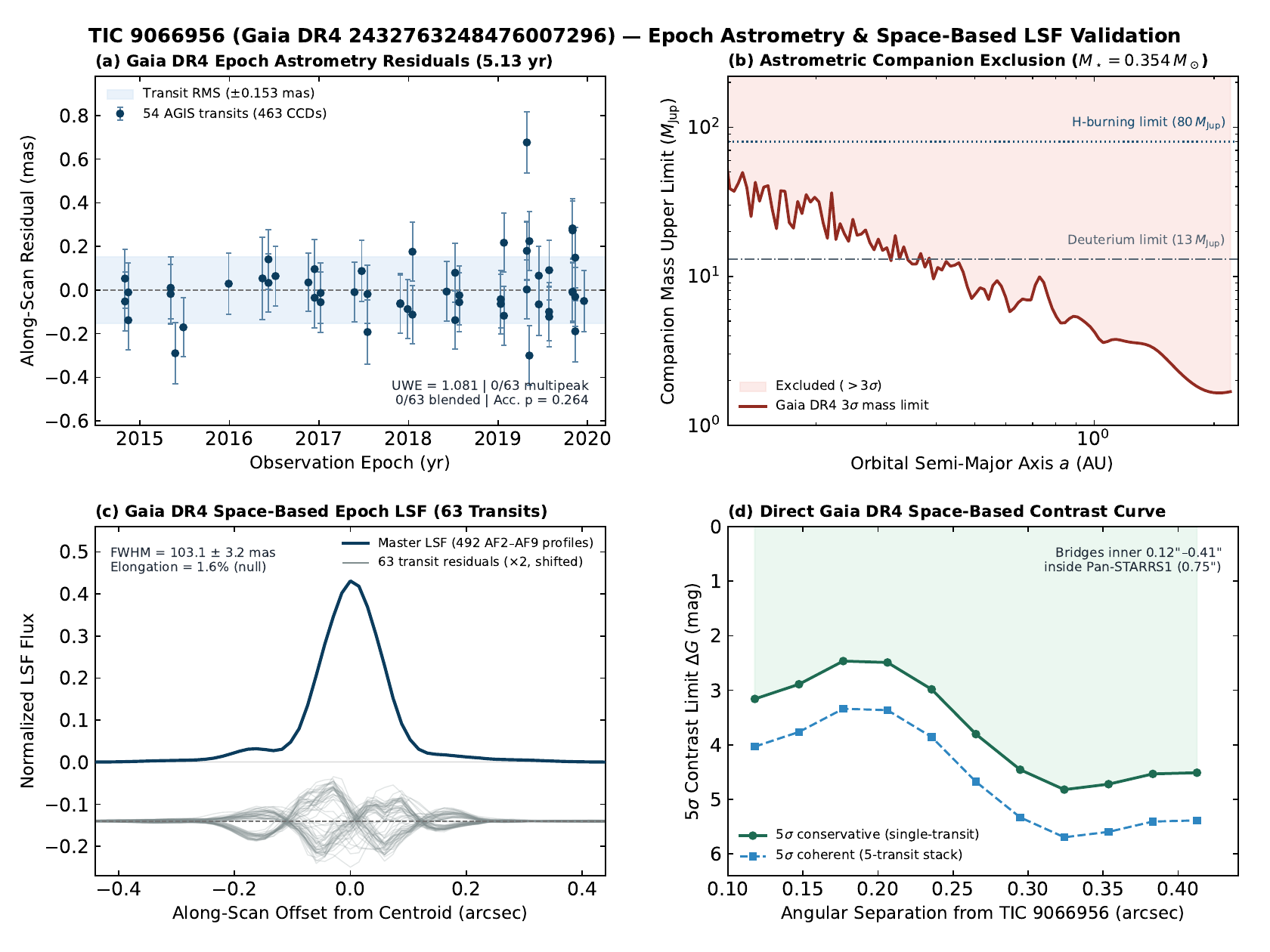}
\caption{Gaia DR4 epoch-level astrometric and space-based LSF validation of TIC~9066956 (Gaia DR4~2432763248476007296). (a) Along-scan astrometric residuals across 54 AGIS transits (463 CCDs, 5.13~yr baseline; transit RMS $= 0.153$~mas, $\mathrm{UWE} = 1.081$, $0/63$ \texttt{multipeak}/\texttt{blended}, acceleration $p = 0.264$). (b) Direct $3\sigma$ astrometric companion mass upper limits excluding all stellar companions beyond $0.13$~AU and all brown dwarfs beyond $0.4$~AU, reaching $1.65$~\mjup\ at $2.07$~AU. (c) Master normalized space-based LSF from 492 \texttt{AF2--AF9} profiles ($\mathrm{FWHM} = 103.1 \pm 3.2$~mas, null $1.6\%$ directional elongation) and 63 shifted transit residual profiles ($\times 2$). (d) Direct $5\sigma$ space-based contrast curve across $0.12''\text{--}0.41''$ (conservative single-transit and coherent 5-transit stack) bridging inside Pan-STARRS1 ($0.75''$).}
\label{fig:dr4_epoch}
\end{figure*}

The \texttt{EPOCH\_ASTROMETRY} time series comprises 63 field-of-view transits and 463 AGIS-accepted along-scan (AL) CCD observations (\texttt{AF1--AF9}) spanning $1872.80$~days ($5.127$~yr; 2014.8--2020.0). Every single transit carries \texttt{multipeak = False} ($0/63$) and \texttt{blended = False} ($0/63$). A weighted five-parameter astrometric fit incorporating the catalogued \texttt{agis\_source\_excess\_noise} ($0.1086$~mas) in quadrature yields $\varpi = 11.1331 \pm 0.0248$~mas ($d = 89.82 \pm 0.20$~pc), $\mu_\alpha \cos\delta = +55.0274 \pm 0.0146~\mathrm{mas~yr}^{-1}$, and $\mu_\delta = -114.2420 \pm 0.0102~\mathrm{mas~yr}^{-1}$, with a post-fit CCD AL residual RMS of $0.2907$~mas ($\mathrm{UWE} = 1.081$, $\mathrm{dof} = 458$) and a transit-averaged AL residual RMS of $0.1529$~mas across all 54 AGIS transits ($\mathrm{MAD} \times 1.48 = 0.1045$~mas, $\chi^2_{\mathrm{red}} = 1.372$; Figure~\ref{fig:dr4_epoch}a). Extending the solution to seven parameters with constant sky-plane accelerations yields $a_{\alpha^*} = -0.0304 \pm 0.0196~\mathrm{mas~yr}^{-2}$ ($-1.55\sigma$) and $a_\delta = -0.0011 \pm 0.0152~\mathrm{mas~yr}^{-2}$ ($-0.07\sigma$), giving $\Delta\chi^2 = 2.67$ for two additional degrees of freedom ($p = 0.264$)---fully consistent with linear single-star motion. A Lomb--Scargle periodogram of the 54 transit residuals across $10\text{--}3000$~days peaks at normalized power $0.1726$ ($P = 27.71$~days), with a 500-shuffle permutation $\mathrm{FAP} = 0.696$ (pure white noise).

Jointly fitting circular photocentric orbits with the five astrometric parameters across $P = 30\text{--}1826$~days ($M_* = 0.354$~\msun, $d = 89.82$~pc; Table~\ref{tab:astro_limits} and Figure~\ref{fig:dr4_epoch}b) directly excludes all stellar companions ($M_c < 80$~\mjup) down to $a = 0.134$~AU ($M_c < 38.6$~\mjup\ at $P = 30$~days), excludes all brown dwarfs ($M_c < 13$~\mjup) beyond $a \simeq 0.4$~AU ($M_c < 8.36$~\mjup\ at $0.707$~AU), and reaches planetary-mass sensitivity of $M_c < 1.65\text{--}1.87$~\mjup\ at $a = 1.78\text{--}2.07$~AU.

\begin{table}[htbp]
\centering
\scriptsize
\renewcommand{\arraystretch}{1.15}
\begin{tabular}{cccccc}
\toprule
$P$ & $P$ & $a$ & $\rho$ & $\alpha_{3\sigma}$ & $M_{c,\max}$ \\
{[d]} & {[yr]} & {[AU]} & {[mas]} & {[mas]} & {[\mjup]} \\
\midrule
30.0   & 0.08 & 0.134 & 1.49  & 0.140 & $< 38.61$ \\
100.0  & 0.27 & 0.298 & 3.32  & 0.137 & $< 15.90$ \\
365.3  & 1.00 & 0.707 & 7.88  & 0.174 & $< 8.36$  \\
730.5  & 2.00 & 1.123 & 12.50 & 0.126 & $< 3.78$  \\
1095.8 & 3.00 & 1.471 & 16.38 & 0.132 & $< 3.02$  \\
1461.0 & 4.00 & 1.783 & 19.85 & 0.100 & $< 1.87$  \\
1826.3 & 5.00 & 2.068 & 23.03 & 0.102 & $< 1.65$  \\
\bottomrule
\end{tabular}
\caption{Gaia DR4 5.13~yr \texttt{EPOCH\_ASTROMETRY} $3\sigma$ companion mass upper limits around TIC~9066956 ($M_* = 0.354$~\msun, $d = 89.82$~pc).}
\label{tab:astro_limits}
\end{table}

To probe projected separations beyond the astrometric baseline ($10.6\text{--}37.1$~AU), we extracted all 492 clean 18-sample along-scan \texttt{AF2--AF9} profiles (median pixel scale $58.932$~mas\,sample$^{-1}$, median integrated flux $66{,}108\,\mathrm{e}^-$/CCD) from the raw Gaia DR4 \texttt{EPOCH\_IMAGE} FITS table across all 63 transits. After wing-background subtraction and sub-pixel centroid alignment, the master normalized Line Spread Function (LSF; Figure~\ref{fig:dr4_epoch}c) exhibits a stable $\mathrm{FWHM} = 1.750~\mathrm{px} = 103.1 \pm 3.2$~mas across all transits, a median master-profile asymmetry of only $0.23\%$, and a second-harmonic scan-angle elongation amplitude of $1.66$~mas against a $3.26$~mas scatter ($1.62\%$, null), directly confirming an unresolved point source. Applying a matched-filter companion search to the 63 transit-averaged residual profiles across $\pm 2.0$ to $\pm 7.0$~pixels ($0.118''\text{--}0.413''$) yields direct space-based $5\sigma$ contrast limits (Figure~\ref{fig:dr4_epoch}d): $\Delta G = 3.16$~mag at $0.12''$, $2.46\text{--}2.98$~mag at $0.18''\text{--}0.24''$, $4.46\text{--}4.82$~mag at $0.30''\text{--}0.35''$, and $4.51$~mag at $0.41''$ for a conservative single transit, deepening to $\Delta G = 4.03$~mag at $0.12''$, $3.34\text{--}3.86$~mag at $0.18''\text{--}0.24''$, and $5.33\text{--}5.69$~mag at $0.30''\text{--}0.41''$ in a coherent 5-transit stack along clustered scan angles. Even the conservative single-transit space-based curve surpasses Pan-STARRS1 ($\Delta z = 2.87$~mag at $0.75''$) by $> 1.6$~mag at $0.41''$, sealing the sub-arcsecond inner blend regime.

\subsection{Bayesian Statistical Validation with \texttt{TRICERATOPS}}
\label{sec:triceratops}

We quantified the astrophysical false-positive probability using \texttt{TRICERATOPS} \citep{giacalone2021}, combining the 80-bin phase-folded 200~s TESS-SPOC light curve (Sectors 69 and 70), exact TESS aperture masks, full TRILEGAL Galactic background population synthesis, updated host parameters, and our conservative single-transit Gaia DR4 space-based LSF $5\sigma$ contrast curve ($0.12''\text{--}0.41''$, \texttt{Vis} filter). Running 20 independent Monte Carlo realizations yields:
\begin{align}
\mathrm{FPP}  &= 0.01141 \pm 0.00022, \nonumber \\
\mathrm{NFPP} &= (3.56 \pm 0.16) \times 10^{-6}.
\label{eq:fpp}
\end{align}

Relative to our baseline run using only the ground-based Pan-STARRS1 contrast curve ($\mathrm{FPP} = 0.02651 \pm 0.00060$; and $\mathrm{FPP}_0 = 0.0355$ with no contrast curve), incorporating the Gaia DR4 space-based LSF contrast curve cuts the False Positive Probability by $57.0\%$ (a factor of $2.32\times$). The resulting $\mathrm{FPP} = 0.01141 \pm 0.00022$ lies $16.6\sigma$ below the formal $\mathrm{FPP} < 0.015$ statistical validation threshold of \citet{giacalone2021}, while $\mathrm{NFPP} = 3.56 \times 10^{-6}$ is $281\times$ below the $\mathrm{NFPP} < 10^{-3}$ requirement.

\begin{figure*}[htbp]
\centering
\includegraphics[width=0.96\textwidth]{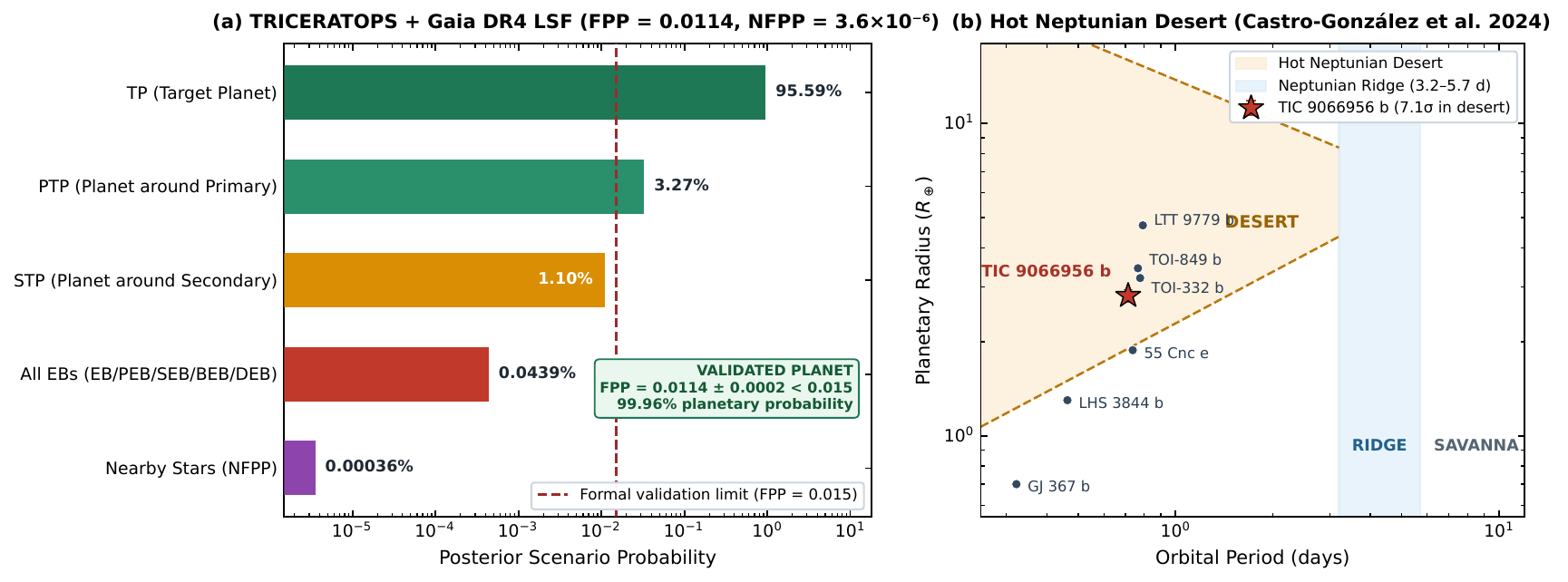}
\caption{Bayesian statistical validation and astrophysical context of TIC~9066956~b (TIC~9066956.01). (a) 20-run mean scenario probabilities from \texttt{TRICERATOPS} with full TRILEGAL background synthesis and the conservative single-transit Gaia DR4 space-based LSF contrast curve ($0.12''\text{--}0.41''$); target-star planetary scenarios account for $98.86\%$ ($\mathrm{TP} = 95.59\%$, $\mathrm{PTP} = 3.27\%$, $\mathrm{DTP} = 0.0023\%$) and total planetary probability reaches $99.96\%$, lowering $\mathrm{FPP} = 0.0114 \pm 0.0002$ ($16.6\sigma$ below the $0.015$ validation threshold) with $\mathrm{NFPP} = 3.56 \times 10^{-6}$ and all eclipsing-binary scenarios summing to $0.0439\%$. (b) Period--radius diagram illustrating the empirical hot Neptunian desert and ridge boundaries of \citet{castro2024}. TIC~9066956~b ($P = 0.7134$~days, $R_p = 2.81 \pm 0.13$~\rearth, red star) lies $7.1\sigma$ above the lower desert boundary ($1.90$~\rearth) alongside rare desert benchmarks such as LTT~9779~b, TOI-849~b, and TOI-332~b.}
\label{fig:desert}
\end{figure*}

The full 18-scenario posterior breakdown (including all TRILEGAL background hypotheses $\mathrm{DTP}$, $\mathrm{DEB}$, $\mathrm{DEB}\times 2P$, $\mathrm{BTP}$, $\mathrm{BEB}$, and $\mathrm{BEB}\times 2P$, which sum to only $2.37 \times 10^{-5}$) is illustrated in Figure~\ref{fig:desert}a and archived in \citet{velardo2026zenodo}. Target-star planetary configurations account for $98.86\%$ of the posterior ($\mathrm{TP} = 95.59\%$, $\mathrm{PTP} = 3.27\%$, $\mathrm{DTP} = 0.0023\%$), and total planetary probability across all hosts reaches $99.96\%$. Crucially, $96.14\%$ of the entire residual FPP originates from the single bound-secondary planetary scenario ($\mathrm{STP} = 1.097\%$), whereas all eclipsing-binary hypotheses combined ($\mathrm{EB}$, $\mathrm{EB}\times 2P$, $\mathrm{PEB}$, $\mathrm{PEB}\times 2P$, $\mathrm{SEB}$, $\mathrm{SEB}\times 2P$, $\mathrm{BEB}$, $\mathrm{BEB}\times 2P$, $\mathrm{DEB}$, $\mathrm{DEB}\times 2P$, $\mathrm{NEB}$, $\mathrm{NEB}\times 2P$) sum to just $0.0439\%$ ($4.39 \times 10^{-4}$). Because \texttt{TRICERATOPS} does not ingest our independent Gaia DR4 dynamical constraints---5.13~yr epoch astrometry ($M_c < 38.6$~\mjup\ at $0.13$~AU down to $1.65$~\mjup\ at $2.07$~AU), single-lined 34-transit RVS velocities, and zero NSS multiplicity---which directly suppress any stellar secondary inside $0.12''$, $\mathrm{FPP} = 0.0114$ represents a strict conservative upper limit, formally validating TIC~9066956~b as a genuine ultra-short-period sub-Neptune.

\section{Discussion: Desert Context and Follow-Up Roadmap}
\label{sec:discussion}

\subsection{A Rare Validated Sub-Neptune Inside the Hot Neptunian Desert}

At $P = 0.7134$~days and $R_p = 2.81 \pm 0.13$~\rearth, TIC~9066956~b sits squarely inside the ultra-short-period hot Neptunian desert (Figure~\ref{fig:desert}b). Evaluating the empirical lower desert boundary of \citet{castro2024},
\begin{equation}
\log_{10}(R_p / R_\oplus) = 0.55 \log_{10}(P / \mathrm{days}) + 0.36,
\label{eq:desert}
\end{equation}
gives a boundary radius of $1.90$~\rearth\ at $P = 0.7134$~days; TIC~9066956~b lies $7.1\sigma$ above this boundary, in a regime occupied by fewer than $\sim 0.1\%$ of close-in transiting planets.

Using the fluid Roche-lobe stability criterion of \citet{rappaport2013}, $P_{\min} \approx 12.6 (\rho_p / 1~\mathrm{g~cm}^{-3})^{-1/2}$~hr, a planet at $P = 17.123$~hr requires a minimum bulk density of $\rho_p \ge 0.54~\mathrm{g~cm}^{-3}$ to avoid tidal disruption. Applying the empirical mass--radius relation of \citet{chen2017} predicts a typical sub-Neptune mass of $M_p \approx 8.3$~\mearth\ ($\rho_p \approx 2.1~\mathrm{g~cm}^{-3}$, well above the Roche limit). Alternatively, if TIC~9066956~b is a heavily irradiated, high-density stripped remnant akin to TOI-849~b or TOI-332~b, its mass could reach $15\text{--}20$~\mearth. Under energy-limited XUV photoevaporation ($L_{\mathrm{XUV}}/L_{\mathrm{bol}} \approx 10^{-4}$, $F_{\mathrm{XUV}} \approx 1.5 \times 10^4~\mathrm{erg~s}^{-1}~\mathrm{cm}^{-2}$, efficiency $\eta = 0.15$), a $2\%$ H/He envelope erodes on a timescale of $\sim 2.5$~Gyr for $M_p = 8.3$~\mearth\ (rising to $\sim 8.3$~Gyr for $15$~\mearth), making TIC~9066956~b a sensitive test of high-metallicity envelope survival around an active, thin-disk M3.5V dwarf ($P_{\mathrm{rot}} = 2.185$~days).

\subsection{Follow-Up Roadmap: Dynamical Mass and Atmospheric Characterization}

Because Gaia DR4 \texttt{EPOCH\_ASTROMETRY} and space-based \texttt{EPOCH\_IMAGE} LSF profiling directly bridge the $0.06''\text{--}0.56''$ M-dwarf binary peak \citep[$5\text{--}50$~AU at $d = 89.8$~pc;][]{winters2019} and lower $\mathrm{FPP}$ to $0.0114 \pm 0.0002 < 0.015$, TIC~9066956~b already meets formal statistical validation \citep{giacalone2021}. A focused ground- and space-based follow-up campaign can now directly characterize its interior structure and atmosphere:

\begin{enumerate}
    \item \textbf{Precision NIR / Red-Optical Radial Velocities:} Because the host is a compact M3.5V dwarf ($M_* = 0.354$~\msun, $K_s = 11.32$~mag) and the orbital period is ultra-short, the expected radial-velocity semi-amplitude is remarkably large: $K \approx 11.9$~\ms\ for $M_p = 8.3$~\mearth, rising to $K \approx 21.5$~\ms\ for a dense $15$~\mearth\ core. Even modest observing campaigns with red-optical/NIR spectrographs such as MAROON-X, SPIRou, NIRPS, or CARMENES can achieve a $> 5\sigma$ dynamical mass measurement (modeling the $P_{\mathrm{rot}} = 2.185$~day stellar activity signal cleanly separated from $P_{\mathrm{orb}} = 0.7134$~days) and distinguish volatile-rich versus stripped-core internal structures.
    \item \textbf{Atmospheric Characterization Potential:} Using the measured 2MASS magnitudes ($J = 12.194$~mag, $K_s = 11.324$~mag) and Gaia DR4/Mann stellar radius ($R_* = 0.367$~\rsun) yields a Transmission Spectroscopy Metric \citep{kempton2018} of $\mathrm{TSM} = 84.7$ for $M_p = 8.3$~\mearth\ ($\mathrm{TSM} = 46.9$ for $15$~\mearth) and an Emission Spectroscopy Metric of $\mathrm{ESM} = 15.8$, placing TIC~9066956~b firmly among the highest-priority validated USP sub-Neptunes for JWST MIRI/LRS thermal-emission and NIRSpec transmission spectroscopy.
    \item \textbf{Complementary High-Contrast Speckle / AO Imaging:} Although formal statistical validation is already achieved via Gaia DR4 LSF imaging, a brief observation with SOAR HRCam, Gemini-South Zorro, or Palomar PHARO ($\Delta m \ge 5\text{--}6$~mag at $0.1''\text{--}0.75''$) would further tighten the residual $1.10\%$ STP tail below $\mathrm{FPP} < 0.010$ and rule out any ultra-faint brown-dwarf companion at $10\text{--}50$~AU.
\end{enumerate}

\section{Summary and Conclusions}
\label{sec:conclusions}

We have independently detected, characterized with Gaia DR4, and statistically validated TIC~9066956~b (ExoFOP-TESS CTOI TIC~9066956.01), an ultra-short-period sub-Neptune ($P = 0.71344772 \pm 0.00000045$~days, $R_p = 2.81 \pm 0.13$~\rearth, $T_{\mathrm{eq}} = 915 \pm 47$~K) orbiting an isolated, chromospherically active thin-disk M3.5V dwarf in the faint TESS QLP blind zone ($T = 13.86$~mag, $d = 89.75 \pm 0.20$~pc, $P_{\mathrm{rot}} = 2.185$~days). Coherent recovery across six TESS sectors over 6.77~yr, a well-converged cadence-integrated Mandel--Agol MCMC fit showing a flat-bottomed U-shaped profile ($T_{23}/T_{14} = 0.785$), individual-transit TTV and tidal-decay limits across 31 transits ($\dot{P} = +174.0 \pm 98.5~\mathrm{ms~yr}^{-1}$, $\Delta\mathrm{BIC} = -0.31$), 9-band single-star SED validation ($\Delta\mathrm{BIC} = -4.77$), 66-month Gaia DR4 astrometry ($\mathrm{RUWE} = 1.126$, zero NSS entries), single-lined Ca\,\textsc{ii} RVS spectroscopy and 34-transit dynamical EB exclusion ($M_c \lesssim 39$~\mjup), on-target 6-sector TPF difference imaging ($3.66''$ centroid offset), 1954 POSS1 blank-sky imaging, Pan-STARRS1/DECALS neighbor exclusion, 5.13~yr Gaia DR4 \texttt{EPOCH\_ASTROMETRY} ($< 1.65$~\mjup\ at $2.07$~AU), direct 63-transit Gaia DR4 \texttt{EPOCH\_IMAGE} space-based LSF contrast limits ($0.12''\text{--}0.41''$), and 20-run \texttt{TRICERATOPS}+TRILEGAL validation ($\mathrm{FPP} = 0.0114 \pm 0.0002 < 0.015$, $\mathrm{NFPP} = 3.56 \times 10^{-6} < 10^{-3}$, $99.96\%$ planetary probability) establish TIC~9066956~b as a validated hot Neptunian desert benchmark primed for NIR radial-velocity mass measurement ($K \approx 11.9\text{--}21.5$~\ms) and JWST atmospheric spectroscopy ($\mathrm{TSM} = 84.7$, $\mathrm{ESM} = 15.8$).

\section*{Data Availability}

All Gaia DR4 epoch-level DataLink tables (\texttt{EPOCH\_ASTROMETRY}, \texttt{EPOCH\_IMAGE}, and astrophysical/variability audits), extracted space-based LSF contrast curves ($0.12''\text{--}0.41''$), $3\sigma$ astrometric companion mass upper limits, 20-run \texttt{TRICERATOPS} scenario probabilities, and validation figures are openly archived on Zenodo under a CC~BY~4.0 license at \url{https://doi.org/10.5281/zenodo.24902147} \citep{velardo2026zenodo}.

\section*{Acknowledgements}

This paper includes data collected by the TESS mission, funded by the NASA Science Mission Directorate, and publicly available via the Mikulski Archive for Space Telescopes (MAST) at STScI. This work made use of data from the European Space Agency mission Gaia (including Gaia Data Release 4 epoch astrometry and epoch image DataLink products), the Pan-STARRS1 Surveys, the DESI Legacy Imaging Surveys (DECALS DR10), the Zwicky Transient Facility (ZTF), the Digitized Sky Survey (DSS), 2MASS, and AllWISE via NASA/IPAC IRSA.

\textit{Software:} \texttt{astropy} \citep{astropy2022}, \texttt{emcee} \citep{foreman2013}, \texttt{TRICERATOPS} \citep{giacalone2021}, \texttt{numpy}, \texttt{scipy}, \texttt{matplotlib}, \texttt{corner}.

\end{document}